\documentclass[11pt,a4paper]{article}
\usepackage{jheppub}
\usepackage[T1]{fontenc}
\usepackage{array,longtable}
\usepackage{slashed}

\makeatletter
\def\fps@figure{tp}
\makeatother

\title{A light Higgs-like dilaton at the crossroads of colliders, naturalness and baryogenesis}

\author[a]{Oleksii Matsedonskyi}
\author[b,c]{and G\'eraldine Servant}
\affiliation[a]{Technische Universit\"at M\"unchen, Physik-Department, James-Franck-Strasse 1, 85748 Garching, Germany}
\affiliation[b]{Deutsches Elektronen-Synchrotron DESY, Notkestra\ss e 85, 22607 Hamburg, Germany}
\affiliation[c]{II. Institute of Theoretical Physics, Universit\"at Hamburg, 22761 Hamburg, Germany}

\emailAdd{oleksii.matsedonskyi@tum.de, geraldine.servant@desy.de}

\abstract{
The dilaton is a well-motivated Higgs-like scalar that can arise from the same dynamics that stabilises the electroweak scale through Higgs compositeness. As the pseudo-Nambu--Goldstone boson of spontaneously broken approximate scale invariance, the dilaton can remain light even when other new particles are beyond direct experimental reach. 
We demonstrate the existence of a light dilaton window -- between approximately 30 and 130~GeV -- that remains open after direct-search and flavour constraints. This experimental window overlaps with important theoretical constraints: its lower edge is compatible with radiative stability, while its upper edge is close to the maximal mass reached in perturbatively controlled minimal Randall--Sundrum radion models.
Exploration of this window can test both natural extensions of the Standard Model and the origin of the baryon asymmetry. Our analysis identifies a potential route to cold electroweak baryogenesis within this window, with sufficient CP violation to account for the observed asymmetry while remaining compatible with electric dipole moment bounds. 
We show how the effective CP-violating operator $|H|^2 W\widetilde W$, which plays a central role in cold electroweak baryogenesis, can arise from CP-violating elementary--composite top-quark mixings. We also suggest that a coupling of the dilaton to $W\widetilde W$ could serve as an alternative source of CP violation.
Independently of baryogenesis, potentially detectable gravitational waves from a dilaton-driven supercooled transition offer a complementary connection between collider signals and cosmology. The reported excesses near 95~GeV provide additional interest. Together, these connections make the light-dilaton window a compelling experimental target; we also discuss how future  colliders could probe it.}

\begin{document}
\maketitle

\section{Introduction}
\label{sec:introduction}

The search for additional scalar particles has become a central part of the LHC programme. Larger datasets and improved analyses continue to sharpen sensitivity to weaker signals and extend the reach towards higher masses. Heavy-resonance searches now probe a wide range of extensions of the Higgs sector~\cite{ATLAS:2020zz,CMS:2021ww}. This progress, however, leaves gaps at lower masses. Large backgrounds, event-selection thresholds and small production rates can make a light, weakly coupled scalar difficult to detect even when considerably heavier states are strongly constrained. The question is whether this remaining parameter space is simply an unconstrained possibility, or a region where a motivated theory would lead us to look.

The dilaton provides a concrete example of the latter, connecting two fundamental questions: why the electroweak scale is naturally small, and how the Universe acquired its matter--antimatter asymmetry~\cite{Bruggisser:2022dilaton,Bruggisser:2018baryon,Bruggisser:2022status,Konstandin:2011cold,Servant:2014bla}.
It can arise as a pseudo-Nambu-Goldstone boson when a new, approximately scale-invariant sector dynamically generates a confinement scale, spontaneously breaking scale invariance.
Its mass is controlled by the effects that explicitly break scale symmetry, allowing it to remain much lighter than the other particles of that sector.

An electroweak-scale dilaton (that we will denote as $\chi$) is particularly well motivated in composite Higgs (CH) models, which address the naturalness of the electroweak scale~\cite{Agashe:2004rs,Panico:2015review}. In these theories, the dilaton properties can be related directly to the scale controlling Higgs naturalness~\cite{Bruggisser:2022dilaton}. A dilaton search therefore tests more than an additional Higgs-like resonance: it can probe the dynamics responsible for protecting the Higgs mass.

We investigate the experimental sensitivity to a composite dilaton at electroweak-scale masses. Its interactions with massive Standard Model (SM) particles are Higgs-like, while additional charged states in the strong sector can substantially enhance its couplings to gluons and photons~\cite{Goldberger:2007dilaton,Bruggisser:2022dilaton}. For motivated coupling choices, a light dilaton below approximately 130~GeV remains compatible with current data. Although its interactions can mediate flavour and CP violation, we find that masses as low as a few tens of GeV can also satisfy flavour and electric dipole moment (EDM) bounds. This compatibility relies on the flavour and CP protection already needed in viable CH scenarios~\cite{Redi:2011flavour,Glioti:2024flavour}.

This experimentally open region overlaps with theoretical expectations. Explicit scale-symmetry breaking from running gauge couplings and elementary--composite quark mixings generates radiative corrections to the dilaton mass. For the benchmarks studied here, the resulting naturalness bounds lie close to the lower experimental limits. There is no comparably universal upper bound: the largest dilaton mass depends substantially on the UV dynamics. We show that, under specified assumptions, a minimal five-dimensional Randall--Sundrum realisation ~\cite{Randall:1999hierarchy} can place the upper mass in the perturbatively controlled regime around 300~GeV, not far from the upper edge of the experimental window.

Beyond electroweak naturalness, the dilaton offers a window into another fundamental question, the origin of the flavour hierarchies in the Standard Model. In models of partial compositeness, these hierarchies can arise from the renormalisation-group evolution of the elementary--composite mixings between the UV scale and the confinement scale of the new strong sector. Since the latter is set by the dilaton vacuum expectation value (VEV), the resulting Yukawa couplings inherit a dependence on the dilaton field. As we will show, this dependence opens up the possibility of probing the UV flavour structure of the theory through measurements of dilaton couplings and flavour observables.

A further motivation comes from the possibility of explaining the matter--antimatter asymmetry through electroweak baryogenesis (EWBG)~\cite{Morrissey:2012ewbg,vandeVis:2025efm}. Confinement of the new strong sector can trigger electroweak symmetry breaking, while elementary--composite mixings can supply the necessary CP violation. One particularly intriguing possibility links baryogenesis directly to the origin of flavour hierarchies discussed above. As the dilaton evolves during the confinement transition, the SM Yukawa couplings can vary across the expanding bubble walls, providing CP-violating sources for charge transport in the surrounding plasma~\cite{Bruggisser:2017lhc}. This mechanism, involving varying top or charm Yukawa couplings, has been explored for intermediate dilaton masses in Refs.~\cite{Bruggisser:2018baryon,Bruggisser:2018transition,Bruggisser:2022status} and extended to heavier dilatons in Ref.~\cite{vonHarling:2023dfl}.

Here, we focus on an alternative mechanism, {\it cold} electroweak baryogenesis, which is particularly well suited to the light-dilaton regime. A light dilaton can support substantial supercooling, delaying the transition until the plasma is much colder than the electroweak scale. Under these conditions, charge transport in the plasma becomes inefficient. Instead, the energy released into bubble walls and coherent Higgs and electroweak gauge fields can drive baryon-number violation through the $SU(2)_L$ chiral anomaly before thermal equilibrium is restored~\cite{Konstandin:2011cold,Bhusal:2025collisions}. Producing the observed asymmetry also requires a sufficiently strong CP-violating source and a suitable reheating history. We focus on the effective operator $|H|^2W\widetilde W$, whose generation does not require the running of the SM Yukawa couplings. We show how CP-violating elementary--composite mixings can generate this operator with a coefficient large enough to account for the observed asymmetry while remaining compatible with the electron EDM bound~\cite{Brod:2013cp,Panico:2017partners,Roussy:2023edm}. We also suggest that the running of the top Yukawa coupling could provide an alternative source of CP violation through an effective dilaton coupling $\chi W\widetilde W$, allowing the evolving dilaton itself to drive baryogenesis. Finally, we argue that the nucleation and reheating temperatures of a dilaton-driven electroweak phase transition can be compatible with cold EWBG in the light-dilaton window.

Independently of baryogenesis, the supercooled transition can generate a stochastic gravitational-wave background~\cite{Konstandin:2011cosmology}, connecting collider searches to the cosmological history of symmetry breaking. Strong signals often accompany fast bubble walls, which can hinder the particle transport needed for conventional electroweak baryogenesis~\cite{Lewicki:2021walls,Cline:2020jre,Dorsch:2021ubz,vandeVis:2025efm}. Cold baryogenesis instead uses the violent field evolution during and after bubble collisions \cite{Bhusal:2025collisions}, making it compatible with the dynamics that can produce an observable gravitational-wave signal. Such an observation would test the phase transition even if another mechanism generated the baryon asymmetry.

By combining direct searches, Higgs measurements and flavour constraints with requirements of radiative stability and bounds on CP violation, we establish the viability of a light composite dilaton and examine its possible connections to baryogenesis and gravitational waves. The hints near 95~GeV add interest~\cite{CMS:2024diphoton,CMS:2022tautau,Biekotter:2023excess}, but our motivation does not depend on them. We also assess, in a preliminary study, how a future lepton collider could probe this light-dilaton window.
The next clue to the origin of the electroweak scale may therefore lie at relatively low masses, where a discovery could connect Higgs naturalness to the cosmological history of electroweak symmetry breaking.

The paper is organised as follows. Section~\ref{sec:eft} introduces the light-dilaton effective field theory (EFT), its phenomenology and its connection to Higgs naturalness. Section~\ref{sec:direct-searches} examines direct searches, the 95~GeV hints and future lepton-collider sensitivity. Section~\ref{sec:flavour} presents flavour and EDM bounds. Section~\ref{sec:rs} studies radiative stability, Higgs--dilaton mixing and Goldberger--Wise stabilisation. Section~\ref{sec:baryogenesis} addresses cold electroweak baryogenesis and the CP-violating source's compatibility with EDM bounds. Section~\ref{sec:conclusions} concludes and summarises the experimental prospects. The appendix provides details of the flavour structure.

\section{The light dilaton EFT}
\label{sec:eft}

\subsection{The dilaton and the origin of the electroweak scale}
\label{sec:eft:naturalness}

In composite Higgs models~\cite{Kaplan:1984ge,Agashe:2004rs,Panico:2015review}, the Higgs emerges as a pseudo-Nambu--Goldstone boson of a new strongly interacting sector. While an approximate global symmetry explains why the Higgs is light compared to the other composite states, a separate dynamical mechanism is needed to explain the origin of the compositeness scale itself. A particularly attractive possibility is that the sector remains approximately conformal over a wide range of energies above its confinement scale, with conformal symmetry eventually being broken spontaneously. In this picture, the compositeness scale is set by the vacuum expectation value (VEV) of the dilaton field $\chi$, the pseudo-Nambu--Goldstone boson of broken scale invariance.

The generation of a large hierarchy of scales can proceed following the Contino-Pomarol-Rattazzi (CPR) picture~\cite{CPR2010,Coradeschi:2013light,Bellazzini:2013fga}. Consider a conformal field theory (CFT) deformed by an almost marginal operator of scaling dimension $4+\epsilon$, with $|\epsilon|\ll1$. The dilaton potential can schematically be written as a sum of a constant quartic and a slowly running quartic,
\begin{equation}
 V(\chi)=\lambda_\chi\chi^4-\lambda_{\rm def}(\chi)\chi^4,\qquad
 \lambda_{\rm def}(\chi)=\lambda_{\rm def}(\chi_{\rm UV})\left(\frac{\chi}{\chi_{\rm UV}}\right)^\epsilon.
 \label{eq:vchi}
\end{equation}
Without running, the quartic potential does not select a nonzero finite scale. The slow evolution of $\lambda_{\rm def}$ can instead drive the effective quartic $\lambda_\chi-\lambda_{\rm def}$ through zero, allowing the potential to develop a minimum at $\chi=\chi_0$ for suitable signs of the coefficients. Minimising the potential gives
\begin{equation}
 \chi_0
 =\chi_{\rm UV}\left(\frac{4}{4+\epsilon}\frac{\lambda_\chi}{\lambda_{\rm def}(\chi_{\rm UV})}\right)^{1/\epsilon}.
\end{equation}
Thus a small $|\epsilon|$ can generate an exponentially large separation between the UV and the confinement scale $\chi_0$, which ultimately sets the electroweak scale. In this mechanism, the same slow running that generates the hierarchy also suppresses the curvature of the dilaton potential (see Section~\ref{sec:rs:loops}), motivating a dilaton lighter than the other composite resonances.

An extended conformal regime is also attractive for another reason: it can account for the large hierarchy of SM fermion masses through renormalization group (RG) evolution. Partial compositeness~\cite{Contino:2010rs,Panico:2015review,Contino:2004fermions} is particularly appealing in this respect, as it allows for a parametrically large separation between the compositeness scale and the UV scale of the conformal dynamics while accommodating an order-one top Yukawa coupling. In this scenario, elementary fermions $\psi$ couple linearly to fermionic CFT operators $\mathcal O$,
\begin{equation}
 \mathcal L_{\rm mix}=
 \lambda_L(\mu)\bar\psi_L\mathcal O_R+
 \lambda_R(\mu)\bar\psi_R\mathcal O_L
 +{\rm h.c.},
 \label{eq:pcintro}
\end{equation}
where we normalise the composite operators so that the mixings $\lambda_{L,R}$ are dimensionless. The scaling dimensions $\Delta_{L,R}$ of the operators $\mathcal O_{L,R}$ determine the RG evolution of the mixings: $\lambda_{L,R}(\mu)\simeq \lambda_{L,R}(\Lambda_{\rm UV})(\mu/\Lambda_{\rm UV})^{\gamma_{L,R}}$, with $\gamma_{L,R}=\Delta_{R,L}-5/2$. Coupling of the elementary fermions to $\mathcal O_{L,R}$ eventually lets them communicate with the composite Higgs boson, while the mixings evaluated at the confinement scale $\mu = m_* \propto \chi_0$ give the SM Yukawa couplings\footnote{The notations in this paper are exchanged compared to the ones used in Refs.~\cite{Bruggisser:2018baryon,Bruggisser:2018transition,Bruggisser:2022status} where $\lambda$ was denoting the SM Yukawas while $y$ was denoting the mixings between the elementary fermions and the composite operators.}
\begin{equation}
 y_\psi\sim\frac{\lambda_L(m_*)\lambda_R(m_*)}{g_*}
 = \frac{\lambda_L(\Lambda_{\rm UV})\lambda_R(\Lambda_{\rm UV})}{g_*}
 \left(\frac{m_*}{\Lambda_{\rm UV}}\right)^{\gamma_L+\gamma_R}.
 \label{eq:SMyukawas}
\end{equation}
Here $g_*$ is a characteristic composite-resonance coupling. Even modest differences in operator dimensions can translate into widely different Yukawa couplings without a corresponding hierarchy in the UV mixing parameters. 

Finally, the conformal picture opens the possibility of a holographic description in terms of a weakly coupled five-dimensional theory. Warped models provide calculable examples of composite Higgs dynamics~\cite{Randall:1999hierarchy,Rattazzi:2000hs,Agashe:2004rs}, including a mechanism for stabilising the radion, the holographic counterpart of the dilaton. We will exploit this connection in Section~\ref{sec:rs:gw} to investigate the expected dilaton mass.

To connect dilaton phenomenology with the naturalness of the electroweak scale, it is crucial to relate the dilaton VEV $\chi_0$, which controls its coupling strength, to the Higgs decay constant $f$. The latter determines the size of generic Higgs compositeness effects and the amount of tuning required to obtain $v=246$~GeV. 
For a typical pseudo-Goldstone composite Higgs, the potential takes the form~\cite{Matsedonskyi:2012ym}
\begin{equation}
 V_H(h)=\alpha\sin^2(h/f)+\beta\sin^4(h/f),
 \label{eq:eft:potential}
\end{equation}
with the minimum $\langle h \rangle=v_{\rm CH}$ satisfying
\[
\xi \equiv \frac{v^2}{f^2}
=\sin^2\!\left(\frac{v_{\rm CH}}{f}\right)
=-\frac{\alpha}{2\beta}.
\]
In the following, we use $v_{\rm CH}\simeq v$, neglecting corrections of order $v^2/f^2$. $\xi$ is the fine-tuning parameter.
Since $\alpha$ and $\beta$ are generically expected to have a comparable size, tuning is needed to ensure $v\ll f$.  
Experimental constraints on Higgs compositeness, on the other hand, favour larger $f$. We take $f$ near the lower end of the phenomenologically viable range, $f=850$~GeV~\cite{Glioti:2024flavour,Grojean:2013qca}, to focus on relatively natural scenarios, with a tuning measure $\xi\simeq0.08$.

We consider QCD-like theories with an $SU(N)$ confining gauge group, for which large-$N$ counting provides a way to estimate how the scales of the low-energy theory are related~\cite{tHooft:1974pnl,Witten:1979kh}. In particular, for a glueball-like dilaton, it relates the Higgs decay constant $f$ to the dilaton VEV $\chi_0$ up to an order-one matching coefficient $c_{h\chi}$~\cite{Bruggisser:2022dilaton}:
\begin{equation}
 \chi_0=c_{h\chi}  \sqrt N f.
 \label{eq:eft:scales}
\end{equation}
A glueball-like dilaton is expected when gluonic dynamics dominate the spontaneous breaking of scale invariance. A meson-like dilaton can also arise if a flavour-singlet fermion condensate drives the breaking~\cite{Bruggisser:2022dilaton}. We focus on the glueball-like case because the phenomenological bounds discussed below disfavor the meson-like benchmark in the low-mass region of interest, and furthermore the glueball-like option has a more transparent interpretation in terms of underlying dynamics.

Large-$N$ counting also provides an estimate for the relation between the typical mass scale of the composite resonances $m_*$ and the decay constant $f$
\begin{equation}
m_*\simeq g_*f,
 \label{eq:gstar}
\end{equation}
where $g_*\simeq 4\pi/\sqrt{N}$ is the characteristic coupling of meson-like composite resonances. 

The relation $\chi_0=c_{h\chi}\sqrt{N} f$ allows the dilaton to be weakly coupled, with a suppressed strength $\propto 1/\chi_0$, without compromising the naturalness of the Higgs sector. As discussed in Section~\ref{sec:rs:gw}, matching the gravitational and gauge sectors of a minimal Randall--Sundrum model to  a common $N$ yields $c_{h\chi}=\sqrt{6}\simeq 2.45$, see Eq.~\eqref{eq:RS-relation}. On the other hand,  four-dimensional lattice studies suggest values around $c_{h\chi}\sim 2$~\cite{Appelquist:2022dilatonEFT,LatKMI:2016xxi}, see discussion below Eq.~\eqref{eq:RS-relation}. To account for the uncertainty in this relation, we consider two benchmark values, 
\begin{equation}
c_{h\chi}=1 \ \mbox{ and } c_{h\chi}=\sqrt{6}.
\label{eq:benchmarks}
\end{equation}
To conclude this part of the introduction, we summarise the scales introduced above and the relations between them:
\begin{itemize}
\item $f$ is the composite Higgs decay constant that sets the scale of Higgs compositeness effects, and the EW scale fine-tuning $\xi=v^2/f^2$.
\item $\chi_0$ is the dilaton VEV and sets the strength of its direct couplings $\propto1/\chi_0$ (see Eq.~\eqref{eq:eft:kappas}). For a glueball-like dilaton, $\chi_0=c_{h\chi}\sqrt{N}\,f$, with $c_{h\chi}=1$ or $\sqrt{6}$ in our benchmarks.
\item $v_{\rm CH}$ is the VEV of the composite Higgs field. The ratio $v_{\rm CH}/f$ is the vacuum misalignment angle.
\item $v=246\,\mathrm{GeV}$ is the electroweak scale, related to the Higgs VEV by $v=f\sin(v_{\rm CH}/f)$.
\item $m_*$ is the characteristic mass scale of the heavier composite resonances, estimated as $m_*\sim g_* f$ with $g_*\simeq 4\pi/\sqrt{N}$.
\end{itemize}

\subsection{Dilaton couplings to SM particles}
\label{sec:eft:couplings}

Having established the connection between the dilaton VEV and the compositeness scale, we now turn to the dilaton interactions through which this connection can be probed experimentally.

We mostly follow the EFT of Ref.~\cite{Bruggisser:2022dilaton}, to which we refer for the derivation of the interactions. A dilaton fluctuation probes the dependence of particle masses on the compositeness scale. In addition, the dilaton can mix with the Higgs. We denote the dilaton-like and Higgs-like mass eigenstates by $\hat\chi$ and $\hat h$, respectively, with
\begin{equation}
 \chi=\chi_0+c_\theta\hat\chi-s_\theta\hat h,\qquad
 h=v_{\rm CH}+c_\theta\hat h+s_\theta\hat\chi,
 \label{eq:eft:mixing}
\end{equation}
where $c_\theta=\cos\theta$, $s_\theta=\sin\theta$, and $\theta$ is the Higgs-dilaton mixing angle. The flavour-diagonal couplings to massive SM particles are (the non-diagonal couplings will be discussed in Section~\ref{sec:flavour})
\begin{equation}
 \mathcal L_{\hat\chi}=\frac{\hat\chi}{v}\left[
 \kappa_V^\chi(2m_W^2 W^+_\mu W^{-\mu}+m_Z^2 Z_\mu Z^\mu)
 -\sum_\psi \kappa_\psi^\chi m_\psi\bar\psi\psi\right],
 \label{eq:eft:lagrangian}
\end{equation}
with
\begin{equation}
 \kappa_V^\chi=s_\theta\sqrt{1-\xi}+c_\theta\frac{v}{\chi_0},
 \qquad
 \kappa_\psi^\chi=s_\theta\sqrt{1-\xi}
       +c_\theta\frac{v}{\chi_0}(1+\gamma_\psi),
 \label{eq:eft:kappas}
\end{equation}
where $\psi$ stands for SM fermions.
The first terms in Eq.~\eqref{eq:eft:kappas} reflect the Higgs admixture $\propto s_\theta$; they assume that the fermion masses are proportional to $\sin(h/f)$~\cite{Panico:2015review}. The second terms $\propto c_\theta$ describe the direct dilaton interaction, which is suppressed by $1/\chi_0$. 
The running of the Yukawa couplings in Eq.~\eqref{eq:SMyukawas} makes the fermion masses sensitive to the dilaton through the confinement scale. This induces an additional dilaton coupling controlled by $\gamma_\psi=\partial\log y_\psi/\partial\log\mu$. In the partial-compositeness example above, $\gamma_\psi=\gamma_L+\gamma_R$. The scale dependence of the electroweak gauge couplings also induces loop-suppressed corrections to the dilaton interactions with massive vectors, which we neglect here.  For the Higgs-like eigenstate the corresponding coupling modifiers with respect to the SM predictions are
\begin{equation}
 \kappa_V^{h}=c_\theta\sqrt{1-\xi}-s_\theta\frac{v}{\chi_0},
 \qquad
 \kappa_\psi^{h}=c_\theta\sqrt{1-\xi}-s_\theta\frac{v}{\chi_0}(1+\gamma_\psi).
 \label{eq:eft:higgs}
\end{equation}

Massless gauge bosons couple to the dilaton through loops of charged particles: the dilaton probes how their mass thresholds affect the running gauge couplings. The contribution from heavy composite states integrated out of the EFT is
\begin{equation}
 \mathcal L_{\hat\chi,\mathrm{gauge}}^{\mathrm{heavy}}
 =\frac{c_\theta\hat\chi}{\chi_0}
 \sum_{a=3,2,1}\frac{\Delta\beta_a}{2g_a}F^a_{\mu\nu}F^{a\mu\nu},
 \label{eq:eft:thresholds}
\end{equation}
where $\Delta\beta_a$ is the heavy-sector contribution to the beta function of the corresponding SM gauge coupling. For SM-charged fundamental strong-sector species, $\Delta\beta_a\propto N$. In our convention the resulting gluon and photon terms read
\begin{equation}
 \mathcal L_{\hat\chi,\mathrm{gauge}}^{\mathrm{heavy}}\supset
 \frac{c_\theta N\hat\chi}{\chi_0}
 \left[\frac{\alpha_s}{12\pi}c_{gg}G^A_{\mu\nu}G^{A\mu\nu}
 +\frac{\alpha_{\rm em}}{8\pi}c_{\gamma\gamma}F_{\mu\nu}F^{\mu\nu}\right].
 \label{eq:eft:explicit-gauge-counting}
\end{equation}
The coefficients $c_{gg}$, $c_{\gamma\gamma}$ and their electroweak analogues can be enhanced beyond order one by the flavour multiplicity of SM-charged species in the strong sector, in addition to the explicit colour factor $N$. 

Partial compositeness~\cite{Contino:2010rs,Panico:2015review,Contino:2004fermions} provides a simple motivation for sizeable $c_{gg}$ and $c_{\gamma\gamma}$. The strong-sector fermionic operators that mix with elementary quarks~\eqref{eq:pcintro} must carry the same SM gauge quantum numbers, so the composite spectrum contains states with both QCD colour and electric charge. As their masses track the confinement scale, integrating them out induces dilaton couplings to gluons and photons through their contributions to the corresponding gauge beta functions. Once the explicit large-$N$ factor in Eq.~\eqref{eq:eft:explicit-gauge-counting} is extracted, order-one coefficients are therefore natural, and several charged species or larger gauge representations can give larger values. Their precise sizes depend on the charge assignments and multiplicities of the strong-sector states.

\section{Direct searches}
\label{sec:constraints}
\label{sec:direct-searches}

\subsection{Collider bounds}
\label{sec:collider}

We now use the properties of the dilaton established in Section~\ref{sec:eft} to explore the sensitivity of direct searches. In particular, the relation between the dilaton VEV $\chi_0$ and the Higgs decay constant $f$ allows us to interpret these searches as a test of the naturalness of the electroweak scale, and to identify the dilaton masses that remain viable in relatively natural composite Higgs scenarios.

To this end, we update the collider analysis of Ref.~\cite{Bruggisser:2022dilaton}, extending it to dilatons lighter than 100 GeV, and including LEP searches. We use HiggsTools~1.3.0~\cite{Bahl:2022higgstools,Bahl:2026higgstools} to rescale SM Higgs production rates and partial widths at the dilaton mass, selecting the most sensitive applicable direct search. In this section, we use $\chi$ and $h$ to denote the mass eigenstates $\hat\chi$ and $\hat h$, respectively.

\begin{figure}
 \centering
 \includegraphics[width=\textwidth]{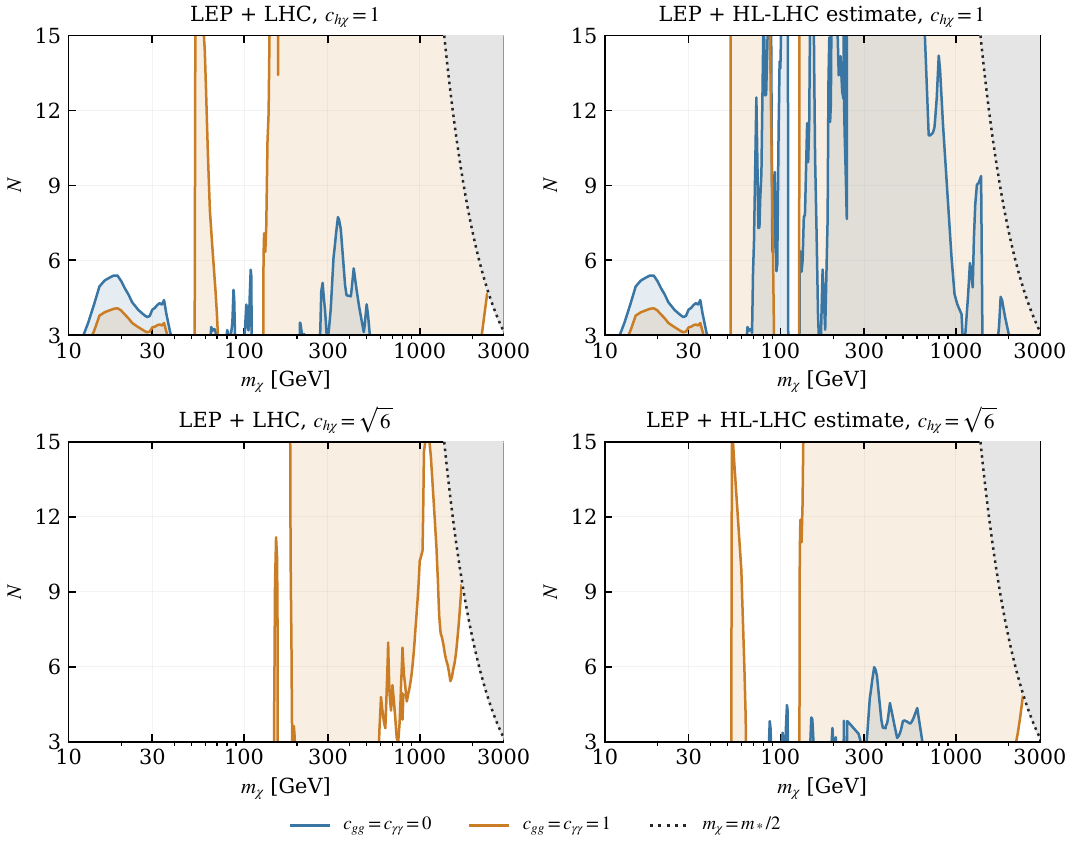}
 \caption{Dilaton direct-search bounds at $f=850$~GeV. Left: current LEP+LHC limits. Right: illustrative HL-LHC estimates described in the text. The upper and lower rows correspond to $c_{h\chi}=1$ and $\sqrt6$, respectively, with $c_{gg}=c_{\gamma\gamma}=0,1$ as labelled. Coloured regions are excluded. The grey region corresponds to $m_\chi>m_*/2=2\pi f/\sqrt N$. We neglect Higgs–dilaton mixing and fermion anomalous dimensions, setting $s_\theta=\gamma_\psi=0$.}
 \label{fig:collider:bounds}
\end{figure}

The distinctive feature of the dilaton is the possible enhancement of its gluon coupling by the multiplicity $N$ of coloured strong-sector constituents, see Eq.~\eqref{eq:eft:explicit-gauge-counting}. At fixed $f$, the tree-level couplings scale as $1/\chi_0\propto1/\sqrt N$, whereas the heavy-sector contribution to the gluon coupling scales as $N/\chi_0\propto\sqrt N$. Thus, for a sizeable $c_{gg}$, gluon fusion can become increasingly efficient at the LHC as $N$ grows. At LEP, by contrast, the $Z\chi$ production rate decreases with $N$, and the enhanced gluonic width suppresses $\mathrm{BR}(\chi\to b\bar b)$, further weakening the $b$-tagged searches.

Below about 70~GeV the main sensitivity comes from LEP searches for $Z\chi$ with hadronic decays~\cite{LEP:2003higgs,DELPHI:2005hadronic}. In the intermediate light-mass range, LHC gluon-fusion searches in $\gamma\gamma$ and $\tau^+\tau^-$ channels are particularly important~\cite{CMS:2024diphoton,CMS:2022tautau}; above the Higgs mass the $WW$ and $ZZ$ channels take over~\cite{ATLAS:2020zz}. Despite the enhanced gluon-fusion rate, LHC sensitivity deteriorates at low masses: the decay products become soft relative to the stringent trigger and acceptance cuts imposed to suppress SM backgrounds.

\begin{figure}
 \centering
 \includegraphics[width=\textwidth]{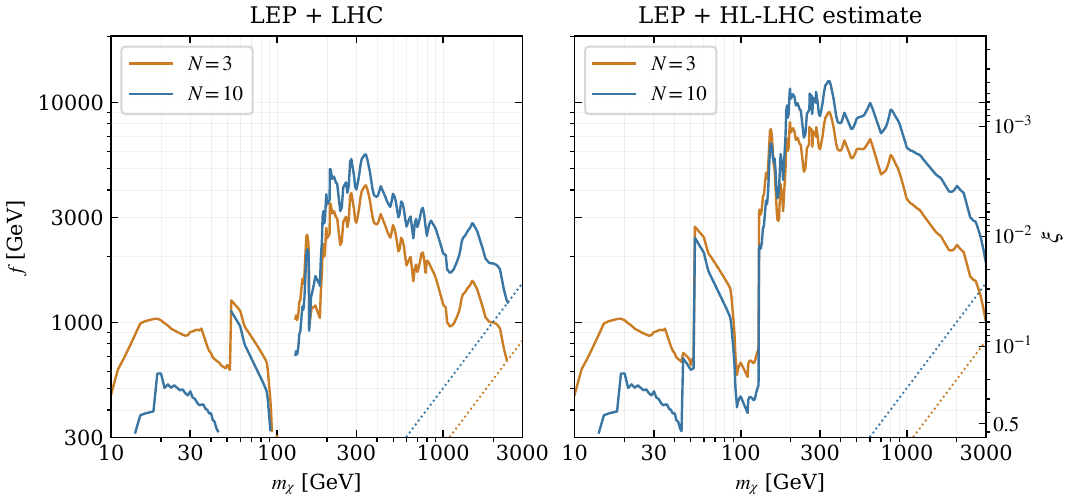}
 \caption{Direct-search reach in $f$ and the EW scale fine-tuning $\xi = v^2/f^2$ for a glueball-like dilaton, with $N=3,10$, $c_{h\chi}=1$ and $c_{gg}=c_{\gamma\gamma}=1$. Left: current LEP+LHC exclusion boundaries. Regions under the lines are excluded. Right: the illustrative HL-LHC extrapolation described in the text. Dotted lines of the corresponding colours delimit the region of validity of our light dilaton EFT, $m_\chi<m_*/2$, where $m_*$ is the mass of the heavier composite resonances.}
 \label{fig:collider:f_bounds}
\end{figure}

Figures~\ref{fig:collider:bounds} and \ref{fig:collider:f_bounds} show the resulting observed bounds at 95\% confidence level in the $(m_\chi,N)$ plane at fixed $f=850$~GeV, and in the $(m_\chi,f)$ plane at fixed $N$, respectively. We neglect Higgs--dilaton mixing and fermion anomalous dimensions, varying the gluon and photon contact interactions and the normalisation $c_{h\chi}$ as indicated in the figures. Exotic Higgs decays $h\to\chi\chi$ are not included: their coupling requires breaking both scale and Higgs shift symmetries and can be very small. 
We restrict the collider analysis to $m_\chi<m_*/2$ to retain a separation from the heavier composite resonances that have been integrated out in the dilaton EFT.
To illustrate how this picture might evolve at the HL-LHC, we rescale the 13~TeV limits by $\sqrt{\mathcal L/(3000~\mathrm{fb}^{-1})}$.

The emerging picture is that, for the sizeable $c_{gg}$ and $c_{\gamma\gamma}$ generically expected in partial compositeness, direct searches have already probed much of the mass range of a composite dilaton with a relatively natural value of $f$, as illustrated by the benchmark $c_{gg}=c_{\gamma\gamma}=1$.
At lower masses, however, their sensitivity drops sharply, leaving a light-dilaton window with an upper edge at around the Higgs mass or somewhat above it, depending on the benchmark. In particular, for $c_{h\chi}=c_{gg}=c_{\gamma\gamma}=1$ this edge lies at approximately $130$~GeV. We will explore this window in the remainder of the paper. We note in passing that a separate region above approximately 1 TeV, depending on the normalisation, can also remain beyond the reach of current searches.

\begin{figure}
 \centering
 \includegraphics[width=0.63\textwidth]{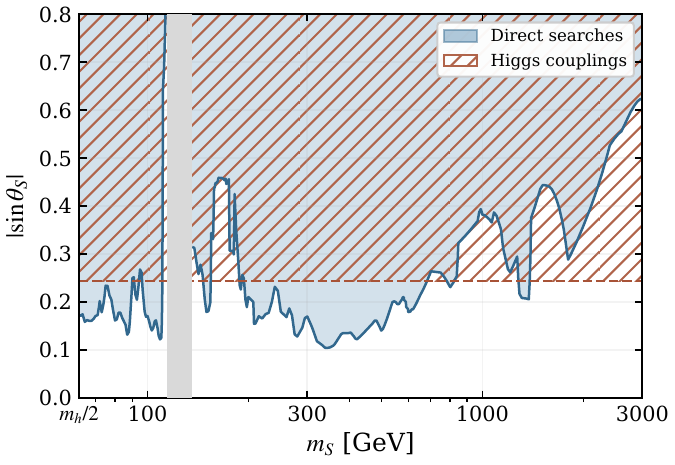}
 \caption{Current direct-search exclusions on the mixing angle $\theta_S$ for a Higgs-portal singlet scalar $S$ as a function of the $S$ mass,  at 95\% CL and an indicative restriction from Higgs couplings, $|\sin\theta_S|\lesssim0.24$~\cite{deBlas:2026HiggsSMEFT}. We neglect $S\to hh$ decays. The grey band near $m_h$ is not evaluated, since overlapping scalar signals require a joint treatment.}
 \label{fig:collider:portal}
\end{figure}

It is instructive to contrast this picture with that of a scalar singlet $S$ interacting with the SM solely through the Higgs portal~\cite{Robens:2015portal}. Its single-scalar production rates are universally suppressed by the square of the Higgs--singlet mixing angle, $\sin^2\theta_S$, while the observed Higgs couplings are rescaled by $\cos\theta_S$ \textcolor{red}. Figure~\ref{fig:collider:portal} compares direct searches with the indirect sensitivity of Higgs coupling measurements~\cite{deBlas:2026HiggsSMEFT}. Taking the mixing sufficiently small therefore allows the singlet to evade direct searches at essentially any mass. Such small mixing can be technically natural, protected by an approximate $Z_2$ symmetry. The dilaton, on the other hand, interacts with SM particles even in the absence of Higgs--dilaton mixing, with a coupling strength $1/\chi_0 \propto 1/f$ tied to the naturalness of the electroweak scale, and that cannot be made arbitrarily small. 

\subsection{The 95 GeV $\gamma\gamma$ and $\tau\tau$ excesses}
\label{sec:excess95}

The excesses reported by ATLAS and CMS near 95~GeV fall within the light-dilaton window that we study. 
The CMS diphoton search finds its largest excess at the mass hypothesis $m_{\gamma\gamma}=95.4$~GeV, with a local significance of $2.9\sigma$~\cite{CMS:2024diphoton}. The ATLAS model-dependent diphoton search also has its largest deviation at $95.4$~GeV, with a local significance of $1.7\sigma$~\cite{ATLAS:2024lowdiphoton}. In the CMS low-mass $\tau\tau$ search, the gluon-fusion excess instead peaks at the mass of $100$~GeV with $3.1\sigma$ local significance; evaluated at $95$~GeV, its local significance is $2.6\sigma$~\cite{CMS:2022tautau}. The much broader ditau mass resolution permits an interpretation near the diphoton mass. 

We use the approximate rate interpretation from Ref.~\cite{Biekotter:2023excess}, which  described this excess by a scalar resonance at 95.4 GeV with signal strengths of
\begin{equation}
 \mu_{\gamma\gamma}^{\rm obs}=0.24^{+0.09}_{-0.08},\qquad
 \mu_{\tau\tau}^{\rm obs}=1.2\pm0.5,
 \label{eq:excess95:inputs}
\end{equation}
where the diphoton input combines ATLAS and CMS analyses. For the dilaton hypothesis, approximating both measurements as gluon-fusion dominated gives the signal strengths
\begin{equation}
 \mu_X=\frac{\sigma(gg\to\chi)\,\mathrm{BR}(\chi\to X)}
 {\sigma_{\rm SM}(gg\to H_{95.4})\,\mathrm{BR}_{\rm SM}(H_{95.4}\to X)},
 \qquad X=\gamma\gamma,\tau\tau.
 \label{eq:excess95:mu}
\end{equation}

We will now test whether a glueball-like dilaton can reproduce their rates while remaining compatible with measurements of the 125~GeV Higgs~\footnote{Alternative interpretations of these excesses have been studied in two-Higgs-doublet models and their singlet extensions, see, for example, Refs.~\cite{Azevedo:2023excess,Biekotter:2023excess,Heinemeyer:2026excess,Lahiri:2026cp95}.}.
To this end we use HiggsSignals in HiggsTools~1.3.0 to evaluate the likelihood~\cite{Bechtle:2020higgssignals,Bahl:2022higgstools,Bahl:2026higgstools}.
We then perform the $\chi^2$ fit for the available Higgs and excess measurements $\chi^2_{\rm joint}=\chi^2_{125}+\chi^2_{\gamma\gamma}+\chi^2_{\tau\tau}$. 
We restrict the analysis to $\chi_0=f\sqrt N$, fixing $c_{h\chi}=1$ and $m_\chi=95.4$~GeV. At $f=850$~GeV we scan $3\leq N\leq15$, $|s_\theta|\leq0.8$, $0\leq c_{gg}\leq2$, $|c_{\gamma\gamma}|\leq5$ and $-2\leq\gamma_\tau\leq2$, keeping all other fermion anomalous dimensions zero, and only retaining points that pass direct-search bounds.

\begin{figure}
 \centering
 \includegraphics[width=.65\textwidth]{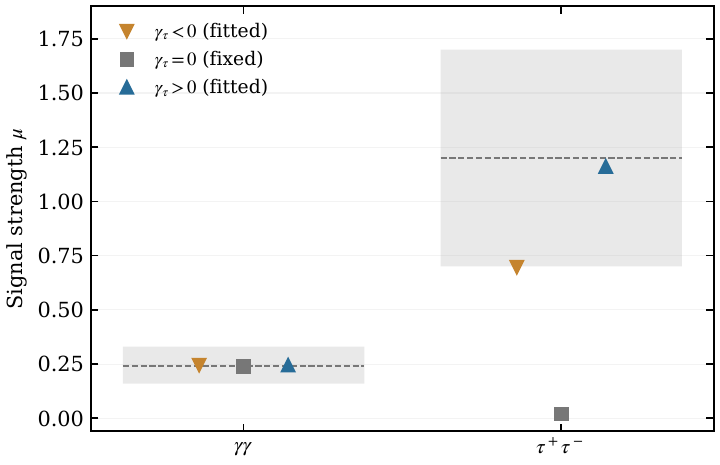}
 \caption{Best-fit signal strengths for the 95.4 GeV excess at ATLAS and CMS for a glueball-like dilaton at $f=850$~GeV, comparing three choices: fitted $\gamma_\tau<0$, fixed $\gamma_\tau=0$, and fitted $\gamma_\tau>0$. Diphoton and ditau rates are shown at separate horizontal positions. Shaded intervals show the one-standard-deviation rate summaries of Eq.~\eqref{eq:excess95:inputs}.}
 \label{fig:excess95:rates}
\end{figure}

Figure~\ref{fig:excess95:rates} shows the fitted diphoton and ditau rates separately for positive, zero, and negative $\gamma_\tau$.  
The best point on the positive-$\gamma_\tau$ branch has $N=4$, $\gamma_\tau=1.519$, $s_\theta=-0.0571$, $c_{gg}=1.232$ and $c_{\gamma\gamma}=-0.520$. It gives $(\mu_{\gamma\gamma},\mu_{\tau\tau})=(0.245,1.161)$.
For the negative-$\gamma_\tau$ branch, the lowest joint $\chi^2$ occurs at $N=3$, $\gamma_\tau=-2$, $s_\theta=-0.1356$, $c_{gg}=0.624$ and $c_{\gamma\gamma}=-1.677$, giving $(\mu_{\gamma\gamma},\mu_{\tau\tau})=(0.246,0.697)$.

With $\gamma_\tau=0$, the ditau rate is difficult to reproduce. Increasing gluon fusion also increases the gluonic width, limiting the gain: $\mu_{\tau\tau}\leq(\kappa_\tau^\chi)^2/\mathrm{BR}_{\rm SM}(H_{95.4}\to gg)$. 
At zero mixing, $f=850$~GeV and $N=3$, this ceiling is about 0.46. Raising the universal fermion coupling through non-zero mixing instead competes with the 125~GeV Higgs measurements. 
A nonzero $\gamma_\tau$ relaxes this link to the other fermions.

The non-vanishing-$\gamma_\tau$ solutions however raise a consistency question. As we show in Section~\ref{sec:rs:mixing}, the running elementary-composite mixings generate the mass mixing between the Higgs and the dilaton, hence $s_\theta$ and $\gamma_\tau$ are related. Taking the positive $\gamma_\tau$ best fit point for concreteness, and adapting Eqs.~\eqref{eq:mix:bottom} and~\eqref{eq:mix:angle} to the tau sector, we find that equal left- and right-handed tau mixings would give an off-diagonal mass term about 30 times too large to reproduce the required mixing angle. Independent left and right mixings however remove this tension. For example the larger mixing can sit near a fixed point, with the running carried by the smaller one: their product still fixes the tau mass and $\gamma_L+\gamma_R=\gamma_\tau$, but their contribution to the running component of the  Higgs potential is suppressed. For example, $\lambda_{\tau L}\simeq0.048$, $\lambda_{\tau R}\simeq1.32$, $\gamma_L\simeq\gamma_\tau$ and $\gamma_R\simeq0$ yield the required mixing magnitude. Although the running of the bottom Yukawa can induce larger Higgs--dilaton mixing at these values of \(m_\chi\) and \(N\) (see Section~\ref{sec:rs:mixing}), a suitable choice of the running of the bottom-quark mixings can also suppress this contribution.

The reported excesses can therefore be accommodated within the dilaton EFT introduced here. Beyond constraining the overall coupling scale $\chi_0$ and the colour multiplicity $N$, the preferred fits favour nonzero running of the tau-sector elementary--composite mixings. If confirmed, these signals could thus probe the flavour structure and renormalisation-group evolution of the underlying strong sector.

\subsection{Discovery potential at lepton colliders}
\label{sec:collider:lepton95}
Future lepton colliders offer a promising way to explore the low-mass dilaton window through associated production with a $Z$ boson. To illustrate their discovery potential, we recast the $\chi\to b\bar b$ CEPC study of Ref.~\cite{Sharma:2025scalar95} at $\sqrt{s}=200$~GeV. We use its available $m_\chi=95.5$~GeV benchmark as a representative point within this window, rather than as a test of the reported excesses. This illustrative, non-exhaustive assessment therefore does not require the dilaton to reproduce either the LEP $b\bar b$ excess~\cite{LEP:2003higgs} or the LHC hints discussed in Section~\ref{sec:excess95}.

\begin{figure}
\centering
 \includegraphics[width=.58\textwidth]{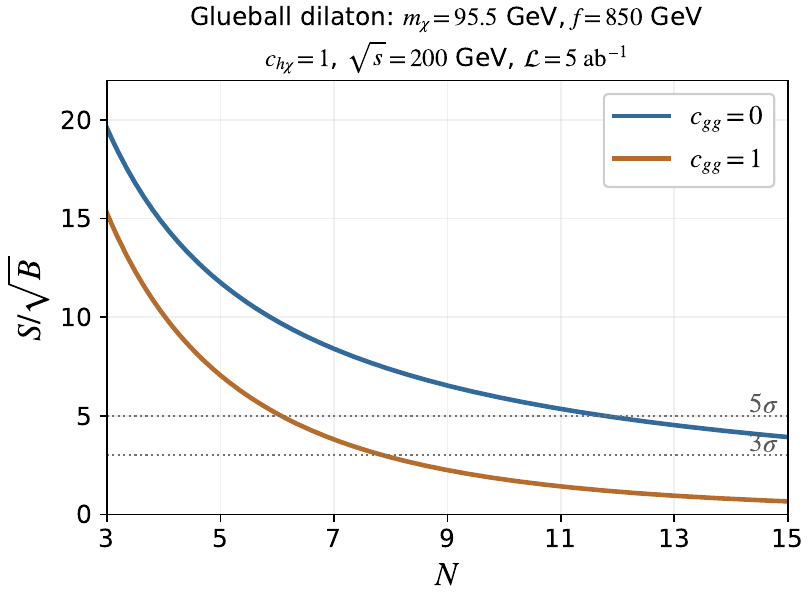}
 \caption{Illustrative reach estimate for a 95.5~GeV glueball-like dilaton with $f=850$~GeV, zero mixing, $\gamma_b=1$, at a circular $e^+e^-$ collider with  $\sqrt{s}$=200~GeV collision energy and 5~ab$^{-1}$ integrated luminosity. Horizontal lines are conventional sensitivity references.}
 \label{fig:collider:lepton95}
\end{figure}

We consider a glueball-like dilaton with $m_\chi=95.5$~GeV, $f=850$~GeV, zero Higgs mixing and $c_{gg}=0,1$, scanning $3\leq N\leq15$. We choose $\gamma_b=1$, and set the other fermion anomalous dimensions to zero, so that $\kappa_b=2\kappa_Z=2v/(f\sqrt N)$, i.e. $c_{h \chi}=1$. We also set $c_{\gamma\gamma}=0$. The rate modifier, estimated signal, and background are, respectively
\begin{equation}
 \mu_{bb}=\kappa_Z^2\frac{\mathrm{BR}(\chi\to bb)}{\mathrm{BR}_{\rm SM}(H_{95.5}\to bb)},\qquad
 S=S_0\frac{\mathcal L}{500~\mathrm{fb}^{-1}}\frac{\mu_{bb}}{0.1},\qquad
 B=B_0\frac{\mathcal L}{500~\mathrm{fb}^{-1}},
 \label{eq:collider:lepton95}
\end{equation}
where $\mathcal L$ is the luminosity.
We use the published reference counts $(S_0,B_0)=(71,14)$ at $500~\mathrm{fb}^{-1}$ after the deep neural network selection, and recompute branching fractions with HiggsTools. Figure~\ref{fig:collider:lepton95} shows the statistical estimator $S/\sqrt B$ at $\mathcal L=5$~ab$^{-1}$.

The sensitivity curves reach $S/\sqrt B=5$ for $N\lesssim12$ with $c_{gg}=0$,  and for $N\lesssim6$ with $c_{gg}=1$. 
At fixed $N$, the projected significance scales as $S/\sqrt{B}\propto c_{h\chi}^{-2}$, since the $Z\chi$ production rate scales as $\chi_0^{-2}$ and the branching fractions are independent of $c_{h\chi}$. Taking $c_{h\chi}=\sqrt{6}$ reduces the significance by a factor of six, so neither benchmark reaches $5\sigma$, while the $c_{gg}=0$ benchmark peaks at about $3\sigma$ at the low-$N$ end of the scan. 
At the same time, the HL-LHC is not expected to reach \(2\sigma\) sensitivity to the benchmark dilaton scenarios considered here, under our illustrative projection.

This illustrative estimate shows that lepton colliders can test the dilaton for moderate values of $N$, even without Higgs--dilaton mixing, and complement the HL-LHC run. The reduced reach for nonzero $c_{gg}$ reflects the competition between gluonic and bottom decays, motivating studies of complementary decay channels to cover the parameter space more broadly.

\subsection{Heavy vector resonances}
\label{sec:collider:heavyvectors}

\begin{figure}
 \centering
 \includegraphics[width=0.9\textwidth]{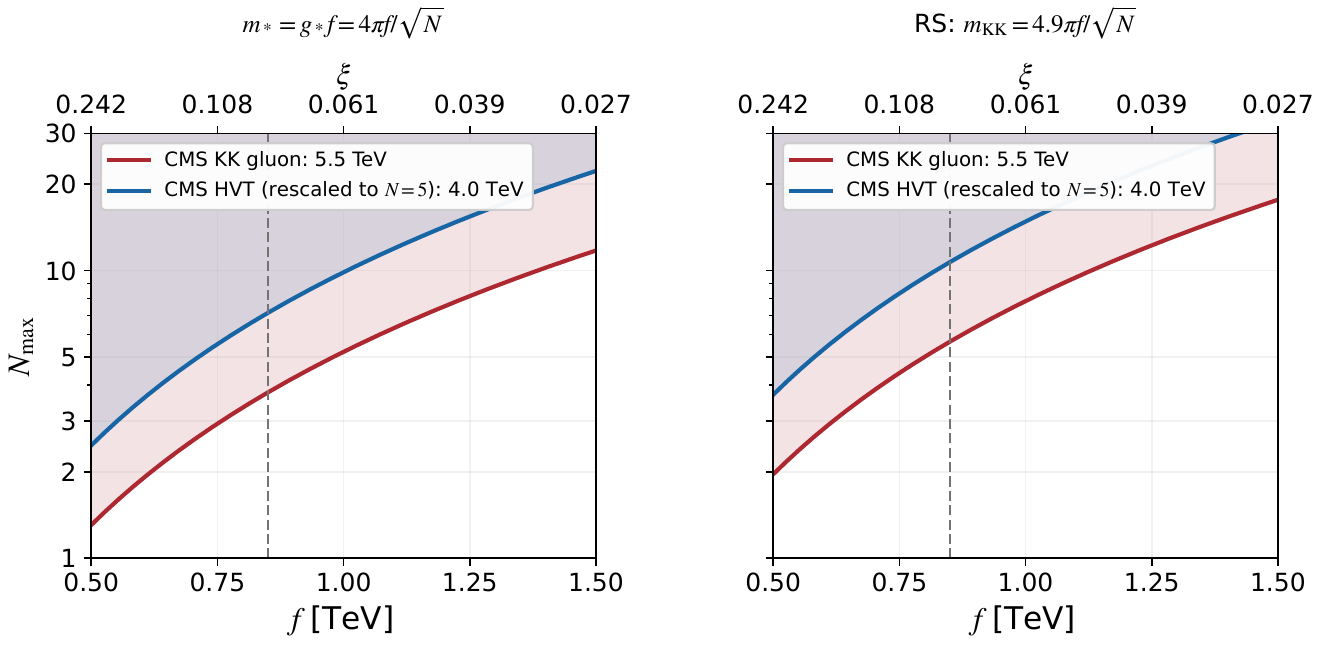}
 \caption{Illustrative upper bounds on $N$ as a function of $f$ and the EW tuning $\xi=v^2/f^2$ from direct searches for heavy vector resonances, using $m_*=g_*f$ (left) and the minimal Randall--Sundrum (RS) mass relation of Eq.~\eqref{eq:collider:kkN} (right). The shaded area is excluded under the stated assumptions. The electroweak-vector mass limit is estimated at $N=5$ and held fixed throughout the plot. The vertical dashed line marks $f=850$~GeV.}
 \label{fig:heavyvectorN}
\end{figure}

The light dilaton is not the only expected manifestation of the new strong dynamics. In particular, if SM quark masses arise through partial compositeness, the strong sector contains EW-charged and coloured fermionic operators and generically also vector resonances carrying the corresponding SM quantum numbers. 
Generic large-$N$ counting estimates their mass as $m_* \sim g_* f$, while in a minimal holographic realization, using the common gravitational and gauge matching of Section~\ref{sec:rs:gw}, we obtain
\begin{equation}
 m_* = m_{\rm KK}\simeq\frac{4.9\pi f}{\sqrt N}.
 \label{eq:collider:kkN}
\end{equation}
Thus a lower limit on the resonance mass translates into an upper limit on $N$ proportional to $f^2$. This does not directly constrain the dilaton, but provides an overall bound on the parameter space.

Current CMS and ATLAS searches exclude benchmark KK gluons with masses below $5.5$ and $4.1$~TeV, respectively, at 95\% CL~\cite{CMS:2026KKgluon,ATLAS:2025KKgluon}. For electroweak vector resonances, the corresponding limits are $4.8$ and $4.4$~TeV in the strongly coupled heavy-vector-triplet benchmark~\cite{CMS:2026HVT,ATLAS:2024HVT}.

The CMS analysis of Ref.~\cite{CMS:2026HVT} adopts the strongly coupled HVT benchmark (model B) with $g_V=3$, whereas in our scenario we expect $g_V\sim g_*=4\pi/\sqrt{N}$. For predominantly elementary light quarks, the production coupling scales as $g^2/g_*$ and hence the Drell--Yan cross section scales as $N$ at fixed mass. For illustration, at $N=5$ this reduces the benchmark production cross section by roughly a factor of four. Rescaling the theory curve in Fig.~4(b) of Ref.~\cite{CMS:2026HVT} accordingly gives an approximate mass limit of $4$~TeV. We use this fixed mass limit below, together with the CMS KK-gluon benchmark limit.

Figure~\ref{fig:heavyvectorN} shows the resulting upper bounds on $N$ as a function of $f$, using the large-$N$ estimate $m_*=g_*f$ and, alternatively, the minimal Randall--Sundrum  spectrum.  
At $f=850$~GeV, the KK-gluon benchmark gives $N\lesssim3.8$ ($5.7$ in RS), while the rescaled electroweak-vector benchmark gives $N\lesssim7.1$ ($10.7$ in RS).

Neither the experimental mass limits nor the relation between the vector masses and $f$ are universal. For both types of vectors, smaller couplings to light quarks or additional decay channels can weaken the searches~\cite{Jung:2010multitop,Azatov:2015compositegluons}. The masses themselves can change if the relation between the Higgs decay constant and the resonance scale differs from the minimal RS prediction, or the naive large-$N$ estimate. The coloured vectors can also be associated with a higher strong-dynamics scale than the electroweak vectors~\cite{Agashe:2018boosteddiboson}. Moreover, the effective values of $N$ determining the gravitational and gauge sectors need not coincide. We therefore do not impose a universal upper bound on $N$ from heavy-vector searches in what follows, but keep in mind that the simplest large-$N$ estimates favour $N\lesssim 10$ for our reference value of $f=850$~GeV.

\section{Flavour and EDM bounds}
\label{sec:flavour}

\subsection{How the dilaton probes flavour}

A light dilaton probes a feature of flavour that is largely invisible to the heavier resonances: how the sources of quark masses change with the confinement scale. To isolate this effect, we first need a composite sector that already satisfies flavour and electroweak constraints. Flavour and CP symmetries in the composite sector offer several ways to achieve this~\cite{Redi:2011flavour,Fitzpatrick:2007rsflavour,Csaki:2009alignment}.
The full range of flavour and CP constructions is too broad to analyse here.
A particularly useful possibility is to distinguish the third generation while treating the first two alike. Such $U(2)$-symmetric patterns were proposed in Refs.~\cite{Barbieri:2012u2,Redi:2012mfv} and further discussed, for example, in Refs.~\cite{Barbieri:2013flavour,Matsedonskyi:2015flavour,Glioti:2024flavour}.

We focus on two $U(2)$-symmetric flavour patterns recently analysed systematically by Glioti et al.~\cite{Glioti:2024flavour}, using their heavy-sector constraints as our baseline. We therefore assume the strong sector to be invariant under $U(2)_U \times U(2)_D$. In their notation, partial left universality (pLU) introduces $U(2)$ breaking via interactions with the right-handed elementary quarks, while partial right universality (pRU) does so via interactions of the left-handed quark doublets. Throughout, we assume custodial $P_{LR}$ protection and loop-suppressed heavy-sector dipole operators.
These two patterns leave room for a low $f$ scale over an appreciable range of $N$, while still allowing non-trivial present-day constraints on a light dilaton and the prospect of observing dilaton-mediated flavour effects in future measurements. For previous studies of dilaton- and radion-mediated flavour violation, we refer the reader to Refs.~\cite{Azatov:2009radionflavour,Huitu:2012radionflavour,Vecchi:2010dilaton}.

The additional flavour effect of the dilaton can be traced back to the same operator that generates quark masses. In partial compositeness, a left-handed and a right-handed elementary quark each mix with the strong sector, which then generates their Yukawa coupling $Y_q$. The composite flavour index is contracted through a $U(2)$ doublet or singlet, giving two contributions in each charge sector $q=u,d$:
\begin{gather}
 Y_q=Y_q^{(2)}+Y_q^{(1)},
 \qquad Y_q^{(a)}\sim\frac{c_{qa}}{g_*}\lambda_{Lq}P_a\lambda_{Rq}^\dagger,\nonumber\\
 P_2=\mathrm{diag}(1,1,0),\quad P_1=\mathrm{diag}(0,0,1).
 \label{eq:flavour:sources}
\end{gather}
Here $\lambda_{Lq},\lambda_{Rq}$ are dimensionless elementary--composite mixing matrices, the real coefficients $c_{qa}$ contain the invariant strong-sector factors, and $P_{1,2}$ project onto the composite flavour singlet and doublet, respectively~\cite{Glioti:2024flavour}. In pLU, the $U(2)$ flavour breaking resides in the right-handed mixings $\lambda_{Ru,d}$, with the same flavour-invariant $\lambda_{Lq}$ for up and down quarks. In pRU the flavour-breaking is located in two different left mixings $\lambda_{Lu,d}$, while $\lambda_{Ru,d}$ are $U(2)$-invariant.

The dilaton coupling measures the scale dependence of the mass matrix. Changing the confinement scale rescales the overall mass normalization and also changes the mixings $\lambda$. This gives the universal and anomalous-dimension contributions to the dilaton--quark coupling in Eq.~\eqref{eq:eft:kappas}. We neglect the small Higgs--dilaton mixing for this discussion. Defining the real effective anomalous dimensions by $\partial Y_q^{(a)}/\partial\log\chi=\gamma_{qa}Y_q^{(a)}$ at $\chi=\chi_0$, and writing $\hat\chi=\chi-\chi_0$, the dilaton interactions in the quark mass basis read
\begin{align}
 \mathcal L_{\hat\chi}
 &=-\frac{v}{\sqrt2}\frac{\hat\chi}{\chi_0}\bar q_LY_{\chi q}q_R+\mathrm{h.c.},\nonumber\\
 Y_{\chi q}
 &=U_q^\dagger\left[(1+\gamma_{q2})Y_q^{(2)}+(1+\gamma_{q1})Y_q^{(1)}\right]V_q.
 \label{eq:flavour:coupling}
\end{align}
Here $U_q,V_q$ are the quark rotation matrices that diagonalize $Y_q$ in Eq.~\eqref{eq:flavour:sources}:
\begin{equation}
 U_q^\dagger Y_qV_q=\widehat y_q,
 \qquad
 \widehat y_u=\mathrm{diag}(y_u,y_c,y_t),\quad
 \widehat y_d=\mathrm{diag}(y_d,y_s,y_b).
\end{equation}
The large anomalous dimensions are produced by the new strong sector and therefore should respect the same flavour $U(2)$ symmetry, but can differ between the composite flavour doublet and singlet, which is reflected in the above expression for the dilaton Yukawa.
Different anomalous dimensions for the singlet and doublet can therefore induce flavour-changing dilaton couplings. For $\gamma_{q1}=\gamma_{q2}$, the dilaton coupling is instead diagonalized simultaneously with the mass matrix. To display both cases, we write
\begin{equation}
 Y_{\chi q}=(1+\gamma_{q2})\widehat y_q+\Delta\gamma_qX_q,
 \qquad
 \Delta\gamma_q=\gamma_{q1}-\gamma_{q2},\quad
 X_q=U_q^\dagger Y_q^{(1)}V_q.
 \label{eq:flavour:blocks}
\end{equation}
Appendix~\ref{app:flavour} collects the explicit mixing matrices together with the approximate rotations $U_q,V_q$.

Let us again emphasize that the flavour symmetry ties together the leading running of the two components of the flavour doublet, while allowing the singlet source to evolve differently. This leaves room for running to explain part of the SM flavour hierarchy, while the remaining SM flavour structure is encoded in the assumed flavour-breaking spurions.

\subsection{$\Delta F=2$}

The first flavour-breaking effect we consider is neutral-meson mixing. Exchanging a dilaton between two flavour-changing vertices generates local four-quark operators, enhanced when the mediator is light. The vertex is $g_{ij}=v(Y_{\chi q})_{ij}/(\sqrt2\chi_0)$ and the effective interaction scales as
\begin{equation}
 \Delta\mathcal L_{\Delta F=2}\sim
 \frac{v^2}{\chi_0^2m_\chi^2}
 (Y_{\chi q})_{ij}^{(*)}(Y_{\chi q})_{kl}^{(*)}
 (\bar q_Lq_R\ \hbox{or}\ \bar q_Rq_L)^2.
\end{equation}

Among neutral-meson mixing observables, the strongest sensitivity for the representative textures comes from bottom mesons (see Appendix~\ref{app:flavour} for details):
\begin{align}
 \chi_0[\mathrm{TeV}]\,m_\chi[\mathrm{GeV}]
 &\gtrsim62.7\,|\Delta\gamma_d a'| &&\text{pRU, }B_d\text{ mixing},\label{eq:flavour:pru-bound}\\
 \chi_0[\mathrm{TeV}]\,m_\chi[\mathrm{GeV}]
 &\gtrsim15.0\,|\Delta\gamma_d b'| &&\text{pLU, }B_s\text{ mixing}.
 \label{eq:flavour:plu-bound}
\end{align}
In pRU, $|a'|=|b'|=1$, whereas pLU uses $|a'|=0.23\simeq\lambda_C$, $|b'|=1$, following the preferred scaling in Ref.~\cite{Glioti:2024flavour}. 

\begin{figure}
 \centering
 \includegraphics[width=\linewidth]{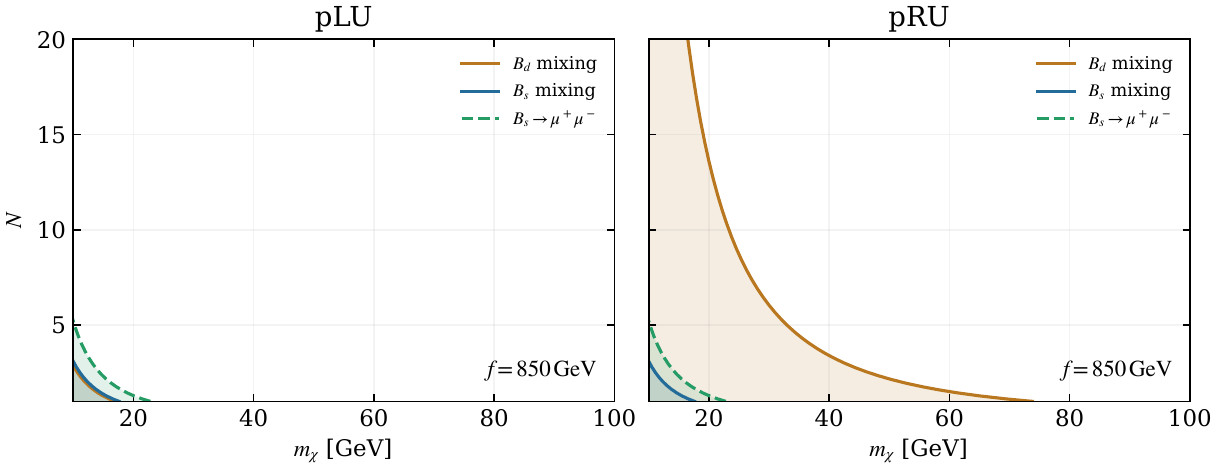}
 \caption{Summary of dilaton-induced flavour bounds in pLU (left) and pRU (right), for $\chi_0=f\sqrt N$, $f=850$~GeV, $|\Delta\gamma_{u,d}|=1$ and zero scalar mixing. Shading marks the excluded side of each boundary. The rare-decay estimates use $\rho_b=\rho_\mu=2$, $|F_7|\sim1$, as discussed in Sections~\ref{sec:flavour:bsgamma} and~\ref{sec:flavour:bsmumu}. The $K,D$ and radiative-dipole estimates lie below the displayed mass window and are omitted.}
 \label{fig:flavour:bounds}
\end{figure}

For a glueball-like state with $\chi_0=f\sqrt N$, the reference boundaries become $m_\chi\gtrsim73.8/\sqrt N$~GeV in pRU and $17.6/\sqrt N$~GeV in pLU at $f=850$~GeV. Figure~\ref{fig:flavour:bounds} compares the bounds from individual meson-mixing channels with those from dilaton-induced rare decays, derived below.

\subsection{$b\to s\gamma$}
\label{sec:flavour:bsgamma}

The same flavour-changing vertices enter $b\to s\gamma$ through a loop. We use the dipole convention of Ref.~\cite{Alguero:2023be}, with $\mathcal N_b=4G_FV^{tb}_{\text{CKM}}V^{ts *}_{\text{CKM}}/\sqrt2$:
\begin{equation}
 \mathcal H_{\rm dip}^{\chi}=-\mathcal N_b\frac{m_b}{16\pi^2}
 \left[eC_7^\chi\bar s_L\sigma_{\mu\nu}b_RF^{\mu\nu}
 +(R\leftrightarrow L,\ C_7^\chi\to C_7^{\prime\chi})\right]+\mathrm{h.c.}
 \label{eq:flavour:dipole-H}
\end{equation}
The amplitudes are dominated by a bottom-quark loop with one off-diagonal coupling $g_{bs,sb}=\frac{v}{\sqrt{2}\chi_0}(Y_{\chi d})_{bs,sb}$, and a diagonal coupling $g_{bb}=\rho_b m_b/\chi_0$. Here $\rho_\psi=(\chi_0/v)\kappa_\psi$ denotes the dilaton-fermion coupling normalised to $m_\psi/\chi_0$, which is typically of order one. We therefore find
\begin{equation}
 C_7^\chi\sim\frac{g_{bb}g_{sb}}{\mathcal N_bm_\chi^2}F_7,
 \qquad
 C_7^{\prime\chi}\sim\frac{g_{bb}g_{bs}^*}{\mathcal N_bm_\chi^2}F_7.
\end{equation}
$F_7$ is a loop function. Inserting the pRU and pLU couplings gives
\begin{equation}
 (C_7^\chi,C_7^{\prime\chi})
 \sim-\frac{\Delta\gamma_d\rho_bm_bm_s}{\mathcal N_b\chi_0^2m_\chi^2}F_7
 \begin{cases}
 b'^*(m_s/m_b,1),&\mathrm{pRU},\\
 b'(1,m_s/m_b),&\mathrm{pLU}.
 \end{cases}
 \label{eq:flavour:dipole-patterns}
\end{equation}
The dominant coefficient is therefore $C'_7$ in pRU and $C_7$ in pLU. 
We then use the fit of Ref.~\cite{Alguero:2023be} to derive the 95\%~CL intervals
\begin{equation}
 C_7^{\rm NP}\in[-0.02,+0.02],\qquad C'_7\in[-0.01,+0.05].
\end{equation}
Taking $|F_7|\sim1$, neglecting evolution from the dilaton scale to $\mu_b$, and using the larger absolute endpoint of each interval gives
\begin{equation}
 \frac{|\Delta\gamma_d\rho_bb'|m_bm_s}
 {|\mathcal N_b|\chi_0^2m_\chi^2}
 \lesssim\begin{cases}0.05,&\mathrm{pRU},\\0.02,&\mathrm{pLU}.\end{cases}
\end{equation}
Using the quark inputs of Appendix~\ref{app:flavour}, $G_F=1.1664\times10^{-5}$~GeV$^{-2}$ and $|V_{tb}V_{ts}|=0.04$, this gives
\begin{equation}
 m_\chi\gtrsim\frac1{\sqrt N}
 \begin{cases}2.0~\mathrm{GeV},&\mathrm{pRU},\\3.2~\mathrm{GeV},&\mathrm{pLU},\end{cases}
 \left(\frac{|\Delta\gamma_d\rho_bb'|}{2}\right)^{1/2}
 \left(\frac{850~\mathrm{GeV}}f\right),\qquad \chi_0=f\sqrt N.
 \label{eq:flavour:bsgamma-bound}
\end{equation}
For $\rho_b\sim1$, the estimated sensitivity therefore lies below the $m_\chi\geq10$~GeV window for every $N\geq1$.

\subsection{$B_s\to\mu^+\mu^-$}
\label{sec:flavour:bsmumu}

A second way to test the same $b$--$s$ coupling is through exchange of a virtual dilaton between the \(b\)–\(s\) current and a muon pair. This contribution already arises at tree level, although the small muon Yukawa limits its size. Assuming a dilaton-muon coupling $g_{\mu\mu}=\rho_\mu m_\mu/\chi_0$, the resulting effective operator is
\begin{align}
 \Delta\mathcal L_{\mu\mu}&=D_R^\mu(\bar sP_Rb)(\bar\mu\mu)
 +D_L^\mu(\bar sP_Lb)(\bar\mu\mu)+\mathrm{h.c.},\nonumber\\
 (D_R^\mu,D_L^\mu)&=\frac{\rho_\mu m_\mu v}{\sqrt2\chi_0^2m_\chi^2}
 \big((Y_{\chi d})_{sb},(Y_{\chi d})_{bs}^*\big)
 \sim-\frac{\Delta\gamma_d\rho_\mu m_\mu m_s}{\chi_0^2m_\chi^2}
 \begin{cases}
 b'^*(m_s/m_b,1),&\mathrm{pRU},\\
 b'(1,m_s/m_b),&\mathrm{pLU}.
 \end{cases}
 \label{eq:flavour:mumu-coefficients}
\end{align}
Here the pseudoscalar meson selects $D_R^\mu-D_L^\mu$, whose magnitude is the same in both textures at leading order. The scalar muon bilinear does not interfere with the SM pseudoscalar amplitude in the unpolarized rate. With $\mathcal N_\mu=\mathcal N_b\alpha/(4\pi)$ and $C_{10}^{\rm SM}\simeq-4.1$, the standard scalar-amplitude parametrization~\cite{DeBruyn:2012lifetime,Buras:2013mumutime} gives
\begin{equation}
 \frac{\Gamma(B_s\to\mu^+\mu^-)}{\Gamma_{\rm SM}}\simeq1+|S_\chi|^2,\qquad
 S_\chi=\sqrt{1-\frac{4m_\mu^2}{m_{B_s}^2}}\,
 \frac{m_{B_s}^2}{2m_\mu(m_b+m_s)}
 \frac{D_R^\mu-D_L^\mu}{\mathcal N_\mu C_{10}^{\rm SM}}.
 \label{eq:flavour:mumu-rate}
\end{equation}

The combined LHCb Run~1--3 measurement gives $\overline{\mathcal B}(B_s\to\mu^+\mu^-)=(3.25^{+0.26+0.13}_{-0.25-0.12})\times10^{-9}$, compared with the SM value $(3.66\pm0.14)\times10^{-9}$~\cite{LHCb:2026mumu,Beneke:2019mumuQED}. A rough two-standard-deviation upper limit for a positive extra rate is about $6\%$; we therefore impose $|S_\chi|^2\lesssim0.06$. 
Substituting either texture and $\chi_0=f\sqrt N$ therefore gives the same estimated boundary,
\begin{equation}
 m_\chi\gtrsim\frac{23~\mathrm{GeV}}{\sqrt N}
 \left(\frac{|\Delta\gamma_d\rho_\mu b'|}{2}\right)^{1/2}
 \left(\frac{850~\mathrm{GeV}}f\right),\qquad\mathrm{pRU\ and\ pLU}.
 \label{eq:flavour:mumu-bound}
\end{equation}
For the reference textures this is weaker than $B_d$ mixing in pRU and comparable to $B_s$ mixing in pLU.

\subsection{Electric dipole moments}
\label{sec:flavour:dem}
\label{sec:flavour:edm}

In this section we will discuss EDM contributions from the generic CP violation carried by the complex elementary--composite mixings. Possible additional CP-violating interactions needed for electroweak baryogenesis will be analysed in Section~\ref{sec:cold:mixings}. As we will justify later on, for this analysis we must extend the expansion to include two additional powers of the elementary--composite mixings. Besides the mass term, they can enter the kinetic terms without an extra loop factor, for example when heavy fermions are integrated out at tree level:
\begin{align}
 \mathcal L_{\rm kin}&=\left[\frac i2\bar q_L\left(\mathbf1+z_L(\chi)\right)\slashed{D}q_L+\mathrm{h.c.}\right]
 +(L\to R),\nonumber\\ 
 z_{L,R}&=\frac1{g_*^2}\sum_{a,\lambda} c_{L,Ra}\lambda_{L,R}P_a\lambda_{L,R}^\dagger .
 \label{eq:flavour:edm-kinetic}
\end{align}
The coefficients $c_{L,Ra}$ are real. Each kinetic correction $z$ is built from the mixings of the corresponding elementary field, with independent coefficients for the different quark sectors. In pRU, the same left-handed doublet $q_L$ couples to both up- and down-type composite sectors through $\lambda_{Lu}$ and $\lambda_{Ld}$, so both matrices contribute to its common kinetic correction $z_L$. In pLU, by contrast, this correction involves only the single mixing matrix $\lambda_{Lq}$. The right-handed up and down quarks have separate kinetic corrections $z_R^u$ and $z_R^d$ in both patterns.

To obtain the physical masses and dilaton couplings, we first normalize the kinetic terms with a field-dependent redefinition,
\begin{equation}
 q_{L,R}\to\left[\mathbf1-\frac12z_{L,R}(\chi)\right]q_{L,R},\qquad
 z_{L,R}(\chi)=z_{L,R}(\chi_0)+\frac{\hat\chi}{\chi_0}\dot z_{L,R}+O(\hat\chi^2).
\end{equation}
Here a dot denotes $\partial/\partial\log\chi$ evaluated at $\chi_0$. We work to first order in $z$ and retain the interaction linear in $\hat\chi$. The same redefinition removes both the vacuum kinetic correction and its linear dilaton dependence. For the fermionic mass matrix $M_0(\chi)$ before normalization, the resulting mass is
\begin{equation}
 M_c(\chi)=M_0(\chi)-\tfrac12\bigl[z_L(\chi)M_0(\chi)+M_0(\chi)z_R(\chi)\bigr]+O(z^2).
 \label{eq:flavour:edm-canonical-mass}
\end{equation}
Its vacuum value is diagonalized by $U_q^\dagger M_c(\chi_0)V_q=\widehat m_q=v\widehat y_q/\sqrt2$. Thus $U_q,V_q$ diagonalize the corrected mass, rather than $M_0$; their leading approximations were used in the preceding subsections. The logarithmic derivative of the same mass function gives the linear dilaton vertex, $C_c=\partial M_c/\partial\log\chi|_{\chi_0}$:
\begin{align}
Y_{\chi q}&=\frac{\sqrt2}{v}U_q^\dagger C_cV_q,\nonumber\\
 C_c&=\dot M_0-\tfrac12(z_L\dot M_0+\dot M_0z_R)
 -\tfrac12(\dot z_LM_0+M_0\dot z_R)+O(z^2),
 \label{eq:flavour:edm-normalized-vertex}
\end{align}
where all quantities in the last line are evaluated at $\chi_0$.
The resulting dilaton couplings can be written as
\begin{align}
 \mathrm{pLU}:\quad (Y_{\chi q})_{ij}
 &=A_q y_i\delta_{ij}+B_q(U_q)_{3i}^*(U_q)_{3j}y_j
 +(H_L^q)_{ij}y_j+y_i(H_R^q)_{ij},\nonumber\\
 \mathrm{pRU}:\quad (Y_{\chi q})_{ij}
 &=A_q y_i\delta_{ij}+B_q y_i(V_q)_{3i}^*(V_q)_{3j}
 +(H_L^q)_{ij} y_j+ y_i(H_R^q)_{ij},
 \label{eq:flavour:edm-coupling}
\end{align}
where we defined
\begin{equation}
 A_q=1+\gamma_{q2},\quad B_q=\Delta\gamma_q,\qquad
 H_L^q =-\tfrac12U_q^\dagger\dot z_LU_q,\qquad
 H_R^q=-\tfrac12V_q^\dagger\dot z_RV_q.
\end{equation}
The $H$ matrices are Hermitian and of order $\lambda^2/g_*^2$, so their products with $\widehat y_q$ are quartic in mixings.  Without $H$, the diagonal entries are real and the two opposite flavour transitions have a real product:
\begin{equation}
 \operatorname{Im}(Y_{\chi q})_{ii}=0,\qquad
 \operatorname{Im}[(Y_{\chi q})_{ij}(Y_{\chi q})_{ji}]=0.
 \label{eq:flavour:edm-leading-zero}
\end{equation}
This implies, in particular, vanishing dilaton-mediated quark EDMs at one-loop order.
The first identity also survives the retained kinetic correction. In pLU the second does too, thus there is no one-loop dilaton-induced EDM or chromo-EDM at this order.

In pRU, the two-coupling product can acquire an imaginary part through the kinetic correction involving the opposite quark sector, since there are two different $\lambda_{Lq}$ matrices.  For down quarks,
\begin{align}
 \operatorname{Im}[(Y_{\chi d})_{ij}(Y_{\chi d})_{ji}]
 &=B_d(y_j^2-y_i^2)
 \operatorname{Im}[(H_L^d)_{\rm opp,ij}(V_d)_{3j}^*(V_d)_{3i}]
 ,\nonumber\\
 (H_L^d)_{\rm opp}&=\frac1{g_*^2}U_d^\dagger
 \sum_ac^\chi_{Lu,a}\lambda_{Lu}P_a\lambda_{Lu}^\dagger U_d,
 \label{eq:flavour:edm-quartic-invariant}
\end{align}
where $c^\chi_{Lu,a}=-\gamma_{Lu,a}c_{Lu,a}$ and $\gamma_{Lu,a}$ denotes the running exponent of the projected left-handed up-sector mixing
\begin{equation}
 \frac{\partial(\lambda_{Lu}P_a)}{\partial\log\chi}
 =\gamma_{Lu,a}\lambda_{Lu}P_a.
\end{equation}

The up-quark result is obtained by $u\leftrightarrow d$. 
Using $Y_u=\lambda_{Lu}D_u$, with $D_u=\operatorname{diag}(\varepsilon_u,\varepsilon_u,\varepsilon_{u3})$, the full opposite-sector tensor in Eq.~\eqref{eq:flavour:edm-quartic-invariant} can be expressed as
\begin{equation}
 (H_L^d)_{\rm opp}=\frac1{g_*^2}V_{\rm CKM}^\dagger\widehat y_u
 \left[\frac{c^\chi_{Lu,1}}{\varepsilon_{u3}^2}V_u^\dagger P_1V_u
 +\frac{c^\chi_{Lu,2}}{\varepsilon_u^2}V_u^\dagger P_2V_u\right]
 \widehat y_uV_{\rm CKM}.
 \label{eq:flavour:edm-pru-full}
\end{equation}
The up-sector tensor follows by interchanging $u,d$ and replacing $V_{\rm CKM}$ by $V_{\rm CKM}^\dagger$. 

A dilaton loop then gives the following contributions to the electric and chromo-electric dipole operators, that are nominally eighth order in mixings~\cite{Lavoura:2003dipoles}
\begin{align}
 \frac{d_{q_i}}e&\sim\frac{Q_qv^2}{32\pi^2\chi_0^2m_\chi^2}
 \sum_jm_j\operatorname{Im}[(Y_{\chi q})_{ij}(Y_{\chi q})_{ji}]F_{\rm dip}(r_j),\nonumber\\
 \widetilde d_{q_i}&\sim\frac{v^2}{32\pi^2\chi_0^2m_\chi^2}
 \sum_jm_j\operatorname{Im}[(Y_{\chi q})_{ij}(Y_{\chi q})_{ji}]F_{\rm dip}(r_j),
 \label{eq:flavour:edm-loop-estimate}
\end{align}
where $r_j={m_j^2}/{m_\chi^2}$ and the $F_{\rm dip}$ function is
\begin{equation}
 F_{\rm dip}(r)
 =\frac{-3+4r-r^2-2\log r}{2(1-r)^3}.
 \label{eq:flavour:edm-loop-function}
\end{equation}
For $r\ll1$, $F_{\rm dip}(r)\simeq\log(1/r)-3/2$, whereas for $r\gg1$, $F_{\rm dip}(r)\simeq1/(2r)$, and $F_{\rm dip}(1)=1/3$.

The neutron EDM bound is $|d_n|<1.8\times10^{-26}\,e\,\mathrm{cm}$ at 90\% confidence level~\cite{Abel:2020nedm}. The relevant light-quark electric and chromo-electric dipoles contribute approximately as~\cite{Pospelov:2001neutron,Brod:2013cp}
\begin{equation}
 \frac{d_n}{e}\simeq(1\pm0.5)
 \left[1.4\frac{d_d}{e}-0.35\frac{d_u}{e}
       +1.1\widetilde d_d+0.55\widetilde d_u\right]
 +\frac{c_s}{3}\frac{d_s}{e}+\frac{\widetilde c_s}{3}\widetilde d_s .
 \label{eq:flavour:edm-neutron}
\end{equation}
 We retain the strange dipoles with $c_s, \tilde c_s \sim1$ or $0.01$, in analogy with Ref.~\cite{Glioti:2024flavour}. 

We evaluate the EDM contributions for $f=850$ GeV, $\varepsilon_{u3}=1$, $\varepsilon_u=0.1,0.3$, $\varepsilon_{d3}=0.03$ and $\varepsilon_d=0.004$, taking $B_u=B_d=1$ and $|c^\chi_{Lq,a}|=1$. No constraint is obtained throughout $10\leq m_\chi\leq100$ GeV.

We do not expect two-loop effects to add relevant bounds in that window for the reference couplings. For real charged-lepton couplings the electron EDM vanishes at two loops, including the usual Barr--Zee diagrams~\cite{BarrZee:1990edm,Brod:2013cp}.

As summarised in Figure~\ref{fig:flavour:bounds}, flavour constraints leave room for a light dilaton, provided the underlying composite Higgs theory already protects flavour and CP. For our reference textures, $B_d$ mixing gives the strongest bound in pRU, while $B_s\to\mu^+\mu^-$ is the leading probe in pLU. The additional dilaton-induced EDM contributions do not further restrict the light-mass window for the benchmarks considered here.

\section{Theoretical expectations for the dilaton mass}
\label{sec:rs}

The precise value of the dilaton mass cannot be predicted without specifying the strongly coupled UV dynamics responsible for its emergence. As we will show, however, rather mild assumptions about these dynamics can already provide meaningful bounds on the minimal composite dilaton mass and its separation from the Higgs mass. Such bounds can be inferred from the radiative contributions to the dilaton potential arising from the running of the elementary–composite quark mixings and the running of the SM gauge couplings.

Establishing an upper bound on the dilaton mass is more model-dependent. To this end, we consider a simple calculable realisation of dilaton dynamics: a five-dimensional Randall--Sundrum model with Goldberger–Wise (GW) stabilisation of the radion, the holographic dual of the four-dimensional dilaton. We will discuss an upper bound on the dilaton mass that can be derived under certain assumptions relating the gravitational and gauge sectors of the five-dimensional theory.

\subsection{Radiative stability of a light dilaton}
\label{sec:rs:loops}
\label{sec:rs:matchedloops}

A small dilaton mass is natural only if the explicit breaking of scale invariance is small at confinement. Elementary--composite interactions contribute to this breaking independently of the mechanism that fixes the vacuum. To quantify their effect, we write the potential of the canonically normalised dilaton as $V(\chi)=\chi^4F(\chi)$ and define $D=d/d\log\chi$. The non-trivial $F(\chi)$ dependence parametrizes explicit breaking of scale invariance. At the $V(\chi)$ minimum $\chi=\chi_0$ we have $V'(\chi_0)=0$ and
\begin{equation}
 4F+DF=0,\qquad m_\chi^2=\chi_0^2(4D+D^2)F.
 \label{eq:loops:potential}
\end{equation}
Note that the dilaton mass vanishes when $F$ becomes independent
of $\chi$, hence the mass directly probes the scale invariance breaking.
For a correction $\delta V=\chi^4\delta F(\chi)$ generated by some scale-invariance breaking effect, we therefore find a correction to the mass
\begin{equation}
 \delta m_\chi^2=\chi_0^2(4D+D^2)\delta F.
 \label{eq:deltam}
\end{equation}
In the absence of unnatural tuning, such corrections should not be much larger than the physical mass. Concretely, we require 
\begin{equation}
 \Delta\equiv\frac{|\delta m_{\chi}^2|}{m_\chi^2}\leq3.
 \label{eq:rsloops:floor}
\end{equation}
We will now test different contributions to the dilaton mass against this condition.

\paragraph{Bottom-quark mixing.} Running of the elementary-composite mixings is a familiar feature of Randall--Sundrum models that can explain the SM fermion mass hierarchy~\cite{Gherghetta:2000warped,Contino:2004fermions}. Even constrained with the $U(2)$ symmetries, such running is generally expected to occur, differentiating the third quark family from the first two, and up-type quarks from down-type, allowing the corresponding mass hierarchies to emerge dynamically. The required large top quark mixings, necessary for reproducing the order-one top Yukawa, are plausibly a result of the mixings reaching fixed points of their RG evolution~\cite{Contino:2004fermions,Vecchi:2015partial}, with a negligible contribution to the scale invariance breaking in the IR. We will therefore focus on the next-heaviest quark of the Standard Model -- the bottom.

The bottom Yukawa constrains the product of the two chiral mixings (see Eq.~\ref{eq:SMyukawas}):
\begin{equation}
 y_b\simeq\frac{\lambda_{bL}\lambda_{bR}}{g_*},
 \label{eq:loops:pc}
\end{equation}
with their running defined by
\begin{equation}
 D\log \lambda_{bL,R}=\gamma_{bL,R},\qquad
 D\log y_b=\gamma_{bL}+\gamma_{bR}\equiv\gamma_b.
\end{equation}
Here $\gamma_b$ is the bottom Yukawa anomalous dimension used in Section~\ref{sec:eft:couplings}. The dilaton dependence follows the renormalisation-scale dependence because the confinement scale, below which the strong-sector states decouple, varies with $\chi$.

Naive dimensional analysis gives the leading correction to the dilaton potential,
\begin{equation}
 \delta F_b\sim\frac{3}{16\pi^2}\frac{g_*^2f^4}{\chi_0^4}
        \left(c_L \lambda_{bL}^2+c_R \lambda_{bR}^2\right),
 \label{eq:loops:bottomF}
\end{equation}
where 3 counts QCD colours and $c_{L,R}$ are order-one coefficients. Taking constant $\gamma_{bL,bR}$ and setting $c_L=c_R=1$, Eq.~\eqref{eq:deltam} gives
\begin{equation}
 \delta m_{\chi,b}^2\sim\frac{3}{16\pi^2}
 \frac{m_*^2f^2}{\chi_0^2}
 \sum_{A=L,R} \lambda_{bA}^2\,2\gamma_{bA}(4+2\gamma_{bA}).
 \label{eq:loops:bottommass}
\end{equation}
A mixing at a fixed point, $\gamma_{bA}=0$, would not contribute to this curvature estimate. For equal mixings, $\lambda_{bL}=\lambda_{bR}=\sqrt{g_*y_b}$ and $\gamma_{bL}=\gamma_{bR}=\gamma_b/2$, the sum reduces to $2g_* y_b\gamma_b(4+\gamma_b)$. Unequal mixings can instead leave most of the running in the smaller mixing, reducing the mass correction even at the same Yukawa coupling and total anomalous dimension.

\begin{figure}
\centering
\includegraphics[width=\textwidth]{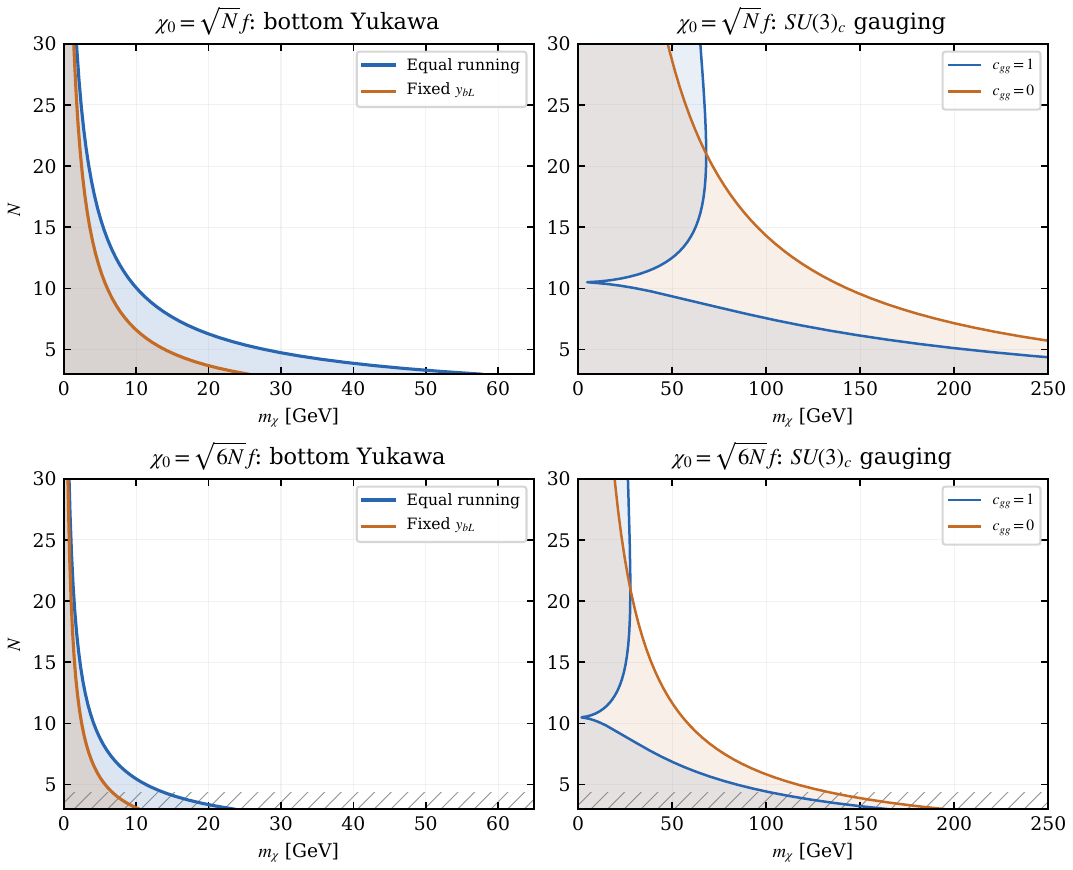}
\caption{Loop-naturalness bounds for $f=850$~GeV and unit NDA matching coefficients, obtained by requiring the corrections to the dilaton mass
to satisfy the naturalness criterion~\eqref{eq:rsloops:floor}. Colour-shaded regions fail to satisfy~\eqref{eq:rsloops:floor}. Top: $\chi_0=\sqrt N f$; bottom: $\chi_0=\sqrt{6N}f$. Left: contribution from the running of the bottom quark Yukawa, with both UV mixings equal to $0.1g_*$ at $\Lambda_{\rm UV}=10^{18}$~GeV, with equal running (blue) or fixed $\lambda_{bL}=0.1g_*$ and running $\lambda_{bR}$ (orange). Right: Contributions from the Standard Model gluons with $g_s=1$ for the collider benchmarks $c_{gg}=1$ (blue) and $c_{gg}=0$ (orange). Lower-row hatching marks $N<4.4$ in the common-$N$ Randall--Sundrum model.}
 \label{fig:loops:combined}
 \label{fig:loops:bottom}
 \label{fig:loops:gauge}
 \label{fig:rsloops}
\end{figure}

To illustrate these possibilities, we assume constant running from $\Lambda_{\rm UV}=10^{18}$~GeV and impose $\lambda_{bL}(\Lambda_{\rm UV})=\lambda_{bR}(\Lambda_{\rm UV})=0.1g_*$. The IR values obey
\begin{equation}
 \lambda_{bA}(m_*)=\lambda_{bA}(\Lambda_{\rm UV})
 \left(\frac{m_*}{\Lambda_{\rm UV}}\right)^{\gamma_{bA}},
 \qquad
 \gamma_b=\frac{\log(0.01g_*/y_b)}{\log(\Lambda_{\rm UV}/m_*)}.
 \label{eq:loops:uv}
\end{equation}
We compare two choices: equal running, and constant $\lambda_{bL}$. Keeping $\lambda_{bL}=0.1g_*$ fixed requires $\lambda_{bR}=10 y_b$, with $\gamma_{bL}=0$ and $\gamma_{bR}=\gamma_b$. Figure~\ref{fig:loops:combined} shows the corresponding mass bounds from Eq.~\eqref{eq:rsloops:floor}. For $f=850$~GeV and $y_b=0.014$, at $N=5$ the bounds are approximately $28$ and $14$~GeV, respectively, for $\chi_0=\sqrt Nf$; they are weaker by $\sqrt6$ for $\chi_0=\sqrt{6N}f$. The comparison illustrates the sensitivity of the lower mass estimate to how the bottom Yukawa and its running are shared between the two mixings. We take $\Lambda_{\rm UV}=10^{18}$~GeV as a benchmark near the highest plausible scale at which the running can begin. For fixed UV mixings, lowering $\Lambda_{\rm UV}$ shortens the RG interval, so reproducing the observed bottom Yukawa requires a larger $|\gamma_b|$. This increases the tuning needed to keep the dilaton light.

\paragraph{Standard Model gauging.}
Among the SM gauge interactions we focus on $SU(3)_c$, which generically gives the largest correction owing to the larger gauge coupling and number of gauge bosons. Following Ref.~\cite{Garriga:2002vf} we can estimate this correction as a result of the mixing between the massless SM gluons and massive composite vectors that acquire a mass correction of order $\delta m_V^2 \propto g_s^2$. The mass of the heavy vectors then contributes to the dilaton effective potential schematically as $\delta V \propto m_V^4 \supset m_V^2 \delta m_V^2$, carrying the non-trivial dependence on the dilaton through the running coupling $g_s(m_V)$. The NDA estimate of this  contribution of the gluons to the dilaton potential is
\begin{equation}
 \delta F_s\sim c_{\rm QCD} \frac{24}{16\pi^2}
 \frac{g_*^2f^4}{\chi_0^4}g_s^2(\chi),
 \label{eq:loops:gaugeF}
\end{equation}
where $24 = 3 \times 8$ counts the polarizations of massive vectors and the multiplicity of the adjoint representation, and $c_{\rm QCD}$ is an order-one coefficient. With $Dg_s=b_3g_s^3/(16\pi^2)$, at leading order in the gauge coupling we obtain
\begin{equation}
 |\delta m_{\chi,s}^2|\sim\frac{192|c_{\rm QCD} b_3|g_s^4}{(16\pi^2)^2}
 \frac{m_*^2f^2}{\chi_0^2}.
 \label{eq:loops:gaugemass}
\end{equation}
Interestingly, the running of $g_s$ relevant for this mass correction is directly connected to the dilaton--gluon coupling controlling gluon-fusion production at colliders. In the convention of Eq.~\eqref{eq:eft:explicit-gauge-counting}, the heavy-sector contribution to the QCD beta function is $\delta b_3=2Nc_{gg}/3$. The one-loop coefficient above confinement is therefore
\begin{equation}
 b_3=-7+\frac23Nc_{gg}.
 \label{eq:loops:betas}
\end{equation}
Figure~\ref{fig:loops:combined} illustrates the mass correction for the same $c_{gg}=0,1$ benchmarks as in the collider analysis. Remarkably, a sizeable dilaton--gluon coupling can suppress the mass correction: for $c_{gg}=1$ the two contributions to the QCD beta function cancel at $N=10.5$. Near this point higher-order running and other sources of scale-invariance breaking, including electroweak gauging, become important. Note that the exact value of $N$ leading to the cancellation depends on $c_{gg}$ that is a free parameter of our description.

\subsection{Higgs--dilaton mixing and level repulsion}
\label{sec:rs:mixing}

The same explicit breaking of scale invariance that limits how light the dilaton can naturally be also induces mixing with the Higgs. For a Nambu--Goldstone Higgs such mixing requires breaking both the Higgs shift symmetry and scale invariance~\cite{Bruggisser:2022dilaton}. Indeed, in the conformal limit the Higgs-dependent potential takes the form $V(h,\chi)= (\chi/\chi_0)^4 V_h(h/f)$, and its mixed derivative vanishes at the Higgs minimum. A nontrivial running of the parameters of $V_h$ can, however, introduce a mixing. While the top-quark mixings provide a large source of Higgs shift-symmetry breaking, their running may be suppressed if they are close to their fixed points. The bottom-quark mixings considered in the previous subsection provide a different, potentially irreducible source of both types of symmetry breaking.

To estimate its effect, we consider a leading Higgs-dependent potential quadratic in the bottom mixings~\cite{Panico:2015review,Matsedonskyi:2012ym},
\begin{equation}
 \delta V_{b,h}\sim\frac{3}{16\pi^2}g_*^2 f^4
 \left(\frac{\chi}{\chi_0}\right)^4
 \left(c_{hL}\lambda_{bL}^2(\chi)+c_{hR}\lambda_{bR}^2(\chi)\right)
 \sin^2\frac{h}{f}.
 \label{eq:mix:bottompotential}
\end{equation}
The coefficients $c_{hL,hR}$ are of order one. Keeping the two mixings independent, and setting these coefficients to one, the off-diagonal mass term is
\begin{equation}
 |m_{h\chi}^2|\sim\frac{3}{16\pi^2}m_*^2
 \frac{2v}{\chi_0}
 \left|\sum_{A=L,R}2\gamma_{bA}\lambda_{bA}^2\right|.
 \label{eq:mix:bottom}
\end{equation}

The presence of this off-diagonal entry has an immediate consequence for the physical mass spectrum:
a nonzero mixing term enforces a minimum separation between the two physical mass eigenvalues, the so-called level repulsion.
Diagonalising the two-by-two scalar mass matrix gives the exact relation~\cite{Bruggisser:2022dilaton}
\begin{equation}
 |m_\chi^2-m_h^2|\geq 2|m_{h\chi}^2|,
 \label{eq:mix:repulsion}
\end{equation}Near degeneracy this implies a minimum mass splitting of order $|m_{h\chi}^2|/m_h$. Furthermore, the mixing angle obeys~\cite{Bruggisser:2022dilaton}
\begin{equation}
 |\sin\theta|=\sqrt{\frac12\left(1-\sqrt{1-
 \frac{4|m_{h\chi}^2|^2}{(m_\chi^2-m_h^2)^2}}\right)}
 \simeq\frac{|m_{h\chi}^2|}{|m_\chi^2-m_h^2|},
 \label{eq:mix:angle}
\end{equation}
where the last approximation holds sufficiently far from the level-repulsion boundary. At the boundary itself the two fields mix maximally.

\begin{figure}
 \centering
 \includegraphics[width=\textwidth]{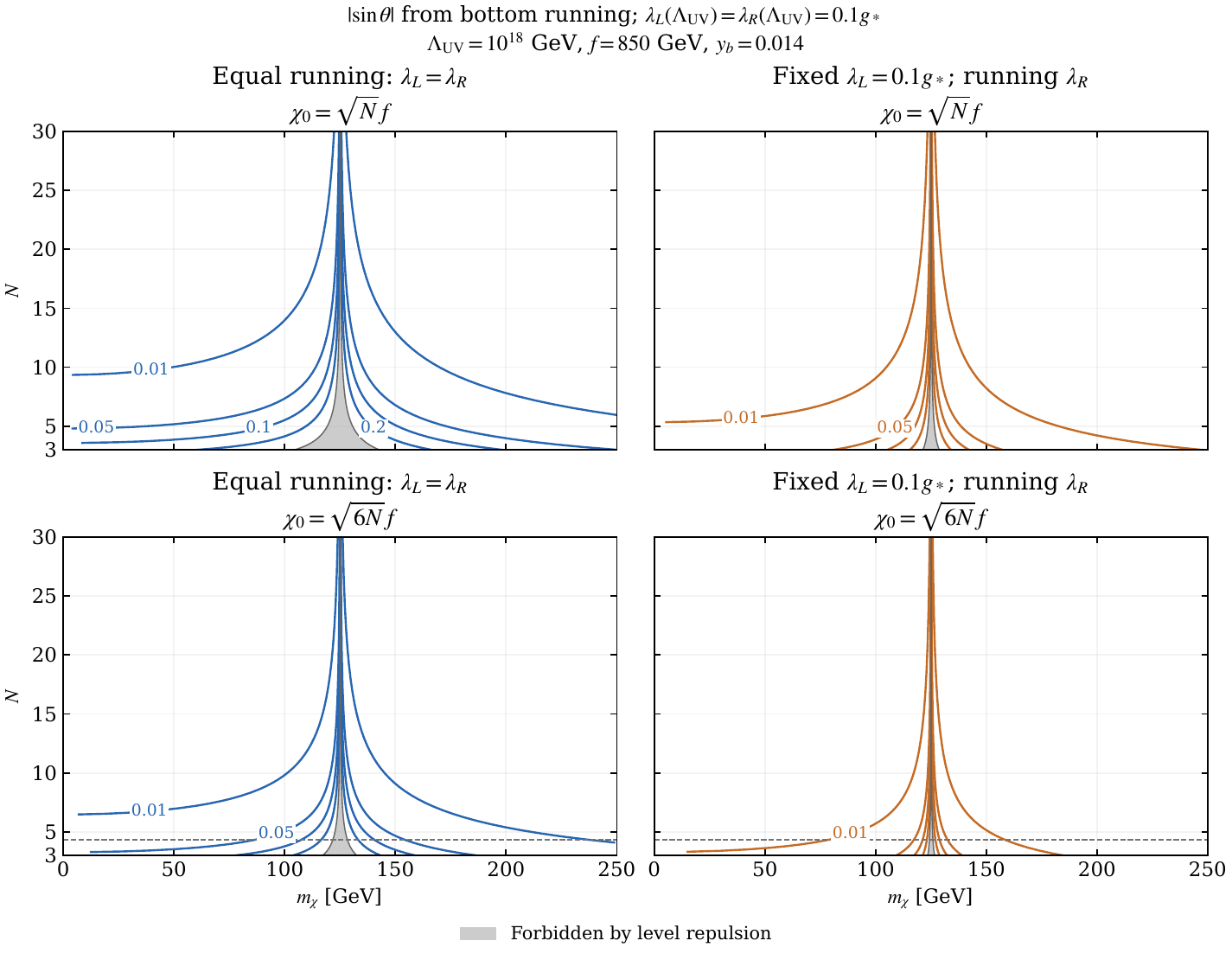}
 \caption{Contours of the estimated $|\sin\theta|$ from Eq.~\eqref{eq:mix:angle}. Both UV mixings are $0.1g_*$ at $\Lambda_{\rm UV}=10^{18}$~GeV. Left: equal running. Right: fixed $\lambda_{bL}=0.1g_*$ and running $\lambda_{bR}$. Top: $\chi_0=\sqrt Nf$; bottom: $\chi_0=\sqrt{6N}f$. The contours are $|\sin\theta|=0.01,0.05,0.1,0.2$. Grey denotes masses excluded by level repulsion. The dashed horizontal line in the lower panels marks $N=4.4$.}
 \label{fig:mix:angle}
\end{figure}

Figure~\ref{fig:mix:angle} compares the resulting constraints and mixing angles for the two running choices used in Figure~\ref{fig:loops:combined}. Keeping one mixing fixed reduces both the level-repulsion interval around the Higgs mass and the mixing away from this interval. 

Higgs coupling measurements further restrict the allowed region. The most precise measurements constrain individual Higgs coupling deviations at the $5$--$10\%$ level at $1\sigma$~\cite{ATLAS:2025HiggsCombination}. If mixing only suppressed the Higgs couplings by a universal factor of $\cos\theta$, this precision would probe mixing angles of order $0.3$. In a composite Higgs model, however, additional model-dependent corrections can reinforce or partially cancel the mixing-induced shifts, as illustrated in Eq.~\eqref{eq:eft:higgs}. Mixing also gives the Higgs access to the dilaton couplings to gluons and photons. These can be enhanced by $N$ and affect gluon-fusion production and the $h\to\gamma\gamma$ decay rate. A quantitative bound on $\theta$ therefore requires a joint fit of the relevant Higgs production and decay channels. Figure~1 of Ref.~\cite{Bruggisser:2022dilaton} illustrates how the interplay between mixing and compositeness shapes the resulting bounds.

In the benchmarks considered here, the dilaton-induced shifts in Higgs couplings are generally small outside a narrow band near the level-repulsion region. Over most of the parameter space, Higgs coupling measurements are therefore more sensitive to generic compositeness corrections of order $v^2/f^2$. We would thus expect compositeness to leave the first imprint in precision Higgs data. Isolating a dilaton contribution would require a fit that accounts for the correlations among coupling shifts predicted by a specific model.

Electroweak gauging also breaks the Higgs shift symmetry and, through the running of the gauge couplings, scale invariance, thereby inducing an analogous mass mixing. The resulting off-diagonal mass term can be comparable to the bottom-induced contribution, but doesn't change the qualitative picture. 

Finally, the simultaneous breaking of scale invariance and of the Higgs shift symmetry also induces interactions that allow for the decay $h\to\chi\chi$. While the running of the bottom mixings can lead to non-negligible decay rates, the resulting bounds are typically weaker or comparable to the other constraints discussed in this work.

In summary, generic sources of simultaneous Higgs shift-symmetry and scale-invariance breaking induce Higgs–dilaton mixing, which restricts the allowed dilaton mass window without eliminating it.

\subsection{Goldberger--Wise stabilisation}
\label{sec:rs:gw}

In contrast to the lower mass estimates, an upper bound requires information about the dynamics that stabilises the dilaton VEV. A particularly simple calculable example is the Goldberger--Wise (GW) mechanism~\cite{Goldberger:1999uk} in the dual 5-dimensional Randall-Sundrum description, in which the radion plays the role of the dilaton,
and the radion mass is controlled by the profile of a 5-dimensional bulk scalar, the so-called Goldberger--Wise scalar. We will show that the requirement of a weakly perturbed AdS geometry leads to a small radion mass relative to the compositeness scale. We will not review the Randall--Sundrum framework in detail, referring the reader to Refs.~\cite{Csaki:2004tasi,Gherghetta:2010tasi} for introductions to warped extra dimensions and their holographic interpretation.

Consider a Randall--Sundrum slice of AdS$_5$, with curvature scale $k$, brane separation $\ell$ and dynamical IR scale $\mu=ke^{-k\ell}$. We take a quadratic bulk potential for the Goldberger--Wise scalar $\Phi$, with bulk mass $m_{\rm GW}$, and stiff boundary potentials imposing $\Phi(0)=k^{3/2}v_{\rm UV}$ and $\Phi(\ell)=k^{3/2}v_{\rm IR}$. Its dimensionless bulk mass parameter is
\begin{equation}
 \epsilon=\sqrt{4+m_{\rm GW}^2/k^2}-2,\qquad
 m_{\rm GW}^2/k^2=\epsilon(4+\epsilon).
 \label{eq:gw:epsilon}
\end{equation}
In the limit of weak gravitational backreaction and a large UV--IR hierarchy, the radion potential is~\cite{Goldberger:1999uk,Rattazzi:2000hs}
\begin{equation}
 V_{\rm GW}=\mu^4\left[
 (4+2\epsilon)\big(v_{\rm IR}-v_{\rm UV}(\mu/k)^\epsilon\big)^2
 -\epsilon v_{\rm IR}^2+\delta\right].
 \label{eq:gw:potential}
\end{equation}
Here $\delta T_{\rm IR}=k^4\delta$ is an IR brane-tension detuning. The radion potential therefore has a four-dimensional scale-invariant quartic form, up to the breaking introduced by a non-zero $\epsilon$, and is conceptually similar to the dilaton potential of Eq.~\eqref{eq:vchi}. 
The radion kinetic term is given by~\cite{Goldberger:1999un}
\begin{equation}
 \mathcal L_{\rm kin}=\frac{Z^2}{2}(\partial\mu)^2,\qquad
 Z^2=24(M_5/k)^3,
 \label{eq:gw:canonical}
\end{equation}
and therefore the canonically normalised dilaton field is $\chi=Z\mu$. The inverse normalisation factor $Z^{-1}$ thus sets the characteristic dilaton coupling strength $g_\chi$.

Defining $A=4+2\epsilon$, $d=\delta/v_{\rm IR}^2$ and $s=\sqrt{\epsilon(4+\epsilon)-4d}$, one finds that the global minimum of the potential satisfies
\begin{equation}
 \frac{\mu_0}{k}=\left[\frac{v_{\rm IR}}{v_{\rm UV}}\right]^{1/\epsilon}
 \left[\frac{4+\epsilon+\operatorname{sign}(\epsilon)s}{4+2\epsilon}\right]^{1/\epsilon}.
 \label{eq:gw:extrema}
\end{equation}
Therefore an IR scale $\mu_0$ of order a TeV (the analogue of the compositeness scale $m_*$) can be generated from a near-Planckian UV scale $k$ with a moderate hierarchy between $v_{\rm IR}$ and $v_{\rm UV}$ and a small positive or negative $\epsilon$.

At the minimum, the canonically normalised tree-level mass is
\begin{equation}
 m_\chi^2=\frac{\mu_0^2}{Z^2}\,
        2A|\epsilon|v_{\rm IR}^2x_0s,
 \label{eq:gw:mass}
\end{equation}
where $x_0\equiv(v_{\rm UV}/v_{\rm IR})(\mu_0/k)^\epsilon$.

To keep the backreaction of the GW scalar on the AdS geometry under control, its brane VEVs $v_{\rm UV}$ and $v_{\rm IR}$ should satisfy~\cite{Goldberger:1999uk,Creminelli:2001th}
\begin{equation}
\mathcal B\equiv\max\!\left(v_{\rm UV}^2,v_{\rm IR}^2\right) (k/M_5)^{3}<1.
 \label{eq:gw:backreaction}
\end{equation}

To express the radion mass in terms of the parameters of our four-dimensional composite Higgs description, we need to relate the gravitational and gauge sectors of the five-dimensional theory. The Higgs decay constant can be linked to the radion VEV via~\cite{Agashe:2004rs}
\begin{equation}
f = \frac{2}{g_5 \sqrt{k}} \mu_0 = \frac{2}{g_5 \sqrt{k}} \frac{1}{2 \sqrt 6} (k/M_5)^{3/2}\chi_0,
\label{eq:ftochi}
\end{equation}
where $g_5$ is the 5D gauge coupling.
We will now perform a matching onto large-$N$ confining theories, assuming that the Higgs is a meson-like state. First, the AdS/CFT matching of the gravity sector gives~\cite{Creminelli:2001th}
\begin{equation}
(k/M_5)^{3/2}  \simeq \frac{4\pi}{N_{\rm grav}},
\end{equation}
where $N_{\rm grav}$ is the effective number of colours of the dual CFT, defined through its central charge, which scales as $N_{\rm grav}^2$.
Second, identifying the coupling $g_5\sqrt{k}$ of the massive gauge-field KK excitations with the large-$N$ meson coupling, we find~\cite{Agashe:2004rs}
\begin{equation}
g_5 \sqrt{k} \simeq \frac{4 \pi}{\sqrt{N_{\rm gauge}}},
\end{equation}
where $N_{\rm gauge}$ is the effective number of colours of the dual CFT, defined through the normalisation of its global symmetry current two-point function, which scales as $N_{\rm gauge}$.
A confining QCD-like theory with fermions in the fundamental representation motivates the identification $N_{\rm gauge} = N_{\rm grav} = N$. For this benchmark, Eq.~\eqref{eq:ftochi} becomes
\begin{equation}
f = \chi_0 /\sqrt{6 N}.
\label{eq:RS-relation}
\end{equation}
The coefficient $\sqrt{6}\simeq 2.4$ is close to values inferred from lattice studies of four-dimensional confining QCD-like theories when the observed light scalar is interpreted as a dilaton~\cite{Appelquist:2022dilatonEFT,LatKMI:2016xxi}.
The question whether these theories produce a parametrically light dilaton remains open, and depends on how exactly chiral and scale symmetries are broken~\cite{Pomarol:2023xcc,GoltermanShamir:2026sill}.

\begin{figure}
 \centering
 \includegraphics[width=0.60\textwidth]{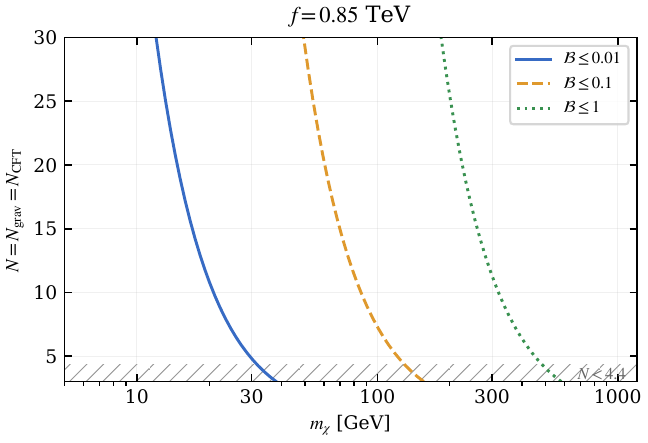}
 \caption{Upper radion mass envelopes from the numerical scan for the indicated bounds on $\mathcal B$, which characterizes the backreaction of the Goldberger-Wise scalar in the minimal Randall-Sundrum framework (Eq.~\eqref{eq:gw:backreaction}), with $f=850$~GeV. Hatching indicates $N<4.4$.}
 \label{fig:gw}
 \label{fig:gw:extended}
\end{figure}

Using this normalisation, we perform a numerical scan to estimate the largest radion mass compatible with small backreaction. We vary the rescaled brane VEVs $u_i\equiv v_i(k/M_5)^{3/2}$ between $0.01$ and $\sqrt{\mathcal B_{\max}}$, taking $d=0,-1$ as representative choices of the brane-tension detuning. We fix $\epsilon$ by requiring $\log(k/\mu_0)\simeq35$ in Eq.~\eqref{eq:gw:extrema}, and evaluate the radion mass using Eq.~\eqref{eq:gw:mass}. Figure~\ref{fig:gw} shows the largest masses found in the scan for different upper limits $\mathcal B_{\max}$ on the backreaction parameter of Eq.~\eqref{eq:gw:backreaction}. The largest masses are obtained for $d=-1$ and negative $\epsilon$. Following Refs.~\cite{Agashe:2007gravitons,vonHarling:2017yew}, we impose the criterion $N_{\rm grav}\gtrsim  4\cdot5^{3/4}/\sqrt{3\pi}\simeq4.4$ to suppress higher-curvature corrections. At $N=15$, the scan gives upper mass estimates of about $17$, $70$ and $260$~GeV for $\mathcal B\leq0.01,0.1,1$.

We stress that the upper mass estimate derived here is specific to the minimal GW setup, with its restrictive assumptions about the bulk scalar potential, boundary conditions, gravitational backreaction and matching to the composite Higgs sector. The regime of large backreaction, in which our expansion is no longer perturbative, can accommodate radion masses comparable to the graviton KK scale~\cite{DaRold:2026radion}. Moreover, extensions of the stabilisation mechanism, such as RG flows involving two fixed points~\cite{Agashe:2019lhy} or self-interactions of the stabilising scalar~\cite{Chacko:2013dra,Mishra:2023lrd}, can separate the generation of the hierarchy from the dynamics determining the dilaton mass. Nevertheless, it is intriguing that the upper mass estimates obtained in this simple and calculable example fall close to the light-dilaton mass range of interest to us.

\section{Cold electroweak baryogenesis in the surviving window}
\label{sec:baryogenesis}

Because the dilaton sets both the confinement scale and the scale of the composite Higgs potential, electroweak symmetry breaking can occur at the same transition that confines the strong sector.
The same approximate scale symmetry that makes a dilaton light can also make the transition into the electroweak-breaking vacuum supercooled: the Universe can remain in the deconfined, electroweak-symmetric phase well below the temperature at which the broken phase becomes energetically preferred. The supercooled confinement transition has been extensively studied in scenarios involving only the dilaton/radion, see e.g.~\cite{vonHarling:2017yew,Baratella:2018pxi}. The interplay between the dilaton and the Higgs and its implications for the electroweak phase transition in composite Higgs models have been explored in Refs.~\cite{Bruggisser:2022status,Bruggisser:2018transition,vonHarling:2023dfl}. The resulting coupled dynamics of the two fields provides a natural setting for cold electroweak baryogenesis~\cite{Krauss:1999bt,GarciaBellido:1999sv,Tranberg:2003gi,Konstandin:2011cold,Bhusal:2025collisions,Kitajima:2026cold,Servant:2014bla}.
When bubbles of the new phase finally nucleate, a substantial fraction of the released energy can initially reside in the scalar fields and bubble walls rather than being transferred to a thermal plasma, and eventually lead to production of non-equilibrium configurations of the Higgs and weak gauge fields as bubbles expand and collide.
Such dynamics can change the topology of the $W$ weak gauge field, measured by its Chern--Simons number 
$N_{\rm CS}=\int d^3x \, g^2/({16\pi^2})\epsilon^{ijk}\,{\text{Tr}}\left[W_i W_{jk}+\frac23i gW_{i}W_{j}W_{k} \right] $~\cite{Bhusal:2025collisions,Kitajima:2026cold}. Through the electroweak anomaly, $\partial_\mu J^{\mu}_B = ({N_f}/({32 \pi^2})) g^2 W_{\mu \nu}^a \tilde{W}^{a, \mu \nu}$, a change in $N_{\rm CS}$ changes baryon number by $\Delta B \propto \Delta N_{\rm CS}$. CP violation can bias this evolution towards one sign, leaving a net baryon asymmetry. A supercooled transition is therefore an opportunity for baryogenesis even when the usual thermal transport mechanism is inefficient 
due to very large bubble wall velocities. 
The goal of this section is to perform several consistency checks of a possibility to realize the two scenarios of Refs.~\cite{Konstandin:2011cold,Servant:2014bla} in the light mass window of our concrete composite dilaton setup. Our focus will be on CP-violation and typical baryogenesis temperatures, rather than on attempting to perform a full phase transition and baryon number production analysis.

\subsection{Two sources of CP violation}
\label{sec:cold:target}

The field evolution described above supplies the departure from equilibrium, but it does not choose between baryons and antibaryons. For that, some CP-violating interaction must bias the evolution of Chern--Simons number. We consider two ways of providing this bias. The first~\cite{Servant:2014bla} uses a QCD axion whose displacement from the minimum is inherited from the early Universe. The second~\cite{Konstandin:2011cold} relies on a CP-violating Higgs--gauge interaction. The two mechanisms share the same nonequilibrium setting, but differ in details that we will discuss now.

A displaced axion allows the effective QCD angle to be appreciable during baryogenesis while relaxing to a negligible value today. Ref.~\cite{Servant:2014bla} showed how this transient strong CP violation could source cold electroweak baryogenesis when the electroweak transition is delayed to temperatures near or below the QCD scale. Approximately scale-invariant potential, associated with a light dilaton, can help provide the required delay. Furthermore, QCD confinement can trigger the completion of the
dilaton phase transition by lowering the potential barrier
as the QCD condensate forms~\cite{vonHarling:2017yew}. QCD dynamics can therefore help release the system from the metastable phase at the same temperatures at which the axion source becomes useful. After the release of the latent heat and its eventual thermalization the temperature can rise significantly above the temperature of bubble nucleation. As long as this temperature remains below approximately 130 GeV, above which thermal sphalerons would wash out the asymmetry, the mechanism can remain viable, although such a reheating will generally dilute the produced baryon number by some amount. As was already stated, we will not analyse the full phase transition dynamics, but will rather discuss in Section~\ref{sec:cold:transition} the feasibility of reaching the sub-GeV nucleation temperatures and staying within the $130$~GeV bound on the reheating temperature.    

The alternative route to produce CP violation is a direct coupling between the Higgs norm and weak-gauge topology, introduced in early studies of electroweak baryogenesis~\cite{Shaposhnikov:1988ground,Dine:1991baryogenesis,Lue:1996pr} and subsequently employed in cold electroweak baryogenesis~\cite{GarciaBellido:1999sv,Tranberg:2003gi,Bhusal:2025collisions,coldbaryo2027}:
\begin{equation}
 \frac{g^2}{32\pi^2}\frac{\zeta}{\Lambda_{HW}^2}
 |H|^2W^a_{\mu\nu}\widetilde W^{a\mu\nu},\qquad
 \widetilde W^{a\mu\nu}=\frac12\epsilon^{\mu\nu\rho\sigma}W^a_{\rho\sigma}.
 \label{eq:cold:operator}
\end{equation}
Here $\Lambda_{HW}$ sets the strength and $\zeta=\pm1$ its sign. Since $W\widetilde W$ is a total derivative, a background with varying Higgs norm makes this interaction a time-dependent bias on Chern--Simons evolution. Bubble expansion and collisions provide precisely such a varying background. 

We will follow the picture of Ref.~\cite{Konstandin:2011cold}, in which the colliding walls transfer their energy into classical scalar field configurations throughout the broken-phase volume. The resulting highly occupied soft Higgs and gauge modes can induce Chern--Simons transitions before thermal equilibrium is established. Their effective temperature $T_{\rm eff}$ characterises the excitation of these modes, rather than the temperature of the thermal plasma: a large amount of energy can initially be concentrated in a small range of momenta, giving $T_{\rm eff}>T_{\rm reh}$, where $T_{\rm reh}$ is the eventual reheating temperature. Translating Eq.~(18) of Ref.~\cite{Konstandin:2011cold} to our operator normalisation, we obtain the estimate for the baryon yield
\begin{equation}
 |Y_B|\equiv\frac{|n_B|}{s}\simeq 8.6\times10^{-11}
 \left(\frac{T_{\rm eff}/T_{\rm reh}}{5}\right)^3
 \left(\frac{59~\mathrm{TeV}}{\Lambda_{HW}}\right)^2,
 \label{eq:cold:yield}
\end{equation}
where $n_B$ is the baryon number density and $s$ is the entropy density.
We adopt $T_{\rm eff}/T_{\rm reh}=5$ as a benchmark~\cite{Konstandin:2011cold}. The numerical factor in Eq.~\eqref{eq:cold:yield} corresponds to the measured value of the baryon asymmetry. As in the previous case using strong CP violation, the reheating temperature should not exceed the sphaleron washout value; we will discuss this constraint in Section~\ref{sec:cold:transition}. 

Importantly, we can estimate the scale of the new effective CP violating operator
\begin{equation}
 \Lambda_{HW}\sim59~\mathrm{TeV}.
 \label{eq:cold:yieldtarget}
\end{equation}
Although this value is an estimate\footnote{A dedicated lattice calculation including the operator (Eq.~\eqref{eq:cold:operator}) is necessary to evaluate  the baryon asymmetry, and will be provided in \cite{coldbaryo2027}.}, it will allow us to perform a non-trivial viability test of the light composite dilaton option for this type of cold baryogenesis mechanism, since our scenario allows to link this CP violation to stringently constrained observables. We will now discuss this connection in detail.
  
\subsection{Higgs--gauge CP violation from the top quark mixing}
\label{sec:cold:mixings}
\label{sec:cold:edm}

To test the viability of the Higgs-gauge source within our specific composite Higgs scenario we will first need to specify the mechanism generating the effective coupling $|H|^2 W \tilde W$.

As was argued in Section~\ref{sec:flavour}, CP symmetry in the new strong sector is important for satisfying the flavour and EDM bounds. The CP-violation is then confined to the elementary-composite mixing. We will therefore construct a mechanism that transfers CP violation from the top-quark mixings to a nonzero coefficient of the $|H|^2W\tilde W$ operator, without relying on suppressed CP violating sources from the inter-generational quark mixing. 

A single complex top mixing coefficient multiplying one real Higgs-dependent mass function can be removed by a constant rephasing; it does not provide a physical CP phase. Two invariants with different Higgs dependence and a relative phase avoid this conclusion~\cite{Montull:2013couplings,Panico:2017partners}.  Two contributions to the top Yukawa coupling, arising from the mixing of the elementary $t_R$ with two distinct CFT operators in the UV, have previously been exploited for EWBG in Refs.~\cite{Bruggisser:2018baryon,Bruggisser:2018transition,Bruggisser:2022status}. In those studies, the source of CP violation relied on the different dilaton dependence of the two contributions. Here, the presence of two contributions remains crucial, but it is their different Higgs dependence that generates the CP-violating source.
The type and number of different Higgs-dependent functions entering the top mass depend on how the SM fermionic multiplets are embedded into a larger global symmetry group $G$ of the composite sector.
To achieve the desired structure in the $G=SO(5)$ composite Higgs model, we can for example embed $q_L$ in a $\mathbf5$ and $t_R$ in both $\mathbf5$ and $\mathbf{14}$ operators. 
The top mass could then take the following form
\begin{equation}
 M_t(h)
 = \frac{\lambda_L(\lambda_R^{(1)})^\dagger}{g_*}\,f s_h c_h
 + \frac{\lambda_L(\lambda_R^{(2)})^\dagger}{g_*}\,f s_h
 = \frac{\lambda_L(\lambda_R^{(1)})^\dagger}{g_*}\,
   f s_h\bigl(c_h+i\eta\bigr),
 \label{eq:cold:mass}
\end{equation}
where $s_h=\sin(h/f)$ and $c_h=\cos(h/f)$. We choose the
overall phase so that the first term is real, and take the
second contribution to have a purely imaginary relative coefficient,
\begin{equation}
i\eta\equiv(\lambda_R^{(2)})^\dagger/(\lambda_R^{(1)})^\dagger,
\end{equation}
with $\eta\in\mathbb{R}$. We also assume $|\eta|$ to be small, which we will justify in the following.

\begin{figure}[tbp]
 \centering
 \includegraphics[width=0.8\linewidth]{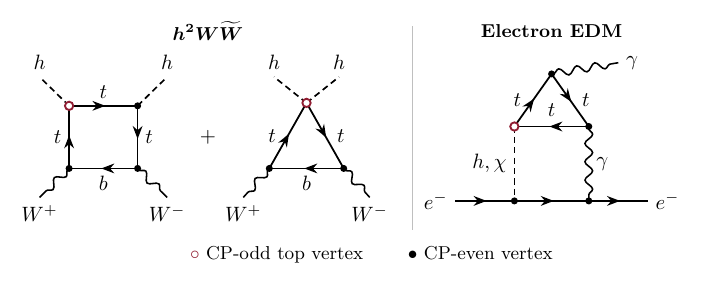}
 \caption{Contributions from the CP-odd top interaction to the $h^2 W\widetilde W$ operator (left) and the electron EDM (right).}
 \label{fig:cold:top-cp-diagrams}
\end{figure}

Expanding the mass term we can find the Higgs couplings. We first rephase the top quark to make its mass real at the electroweak vacuum. The linear and quadratic couplings are then obtained from the first and second derivatives of the rephased mass function with respect to the Higgs field, evaluated at the vacuum and expanded to leading order in $\eta$ and $v^2/f^2$. In particular, a CP-odd component of the Higgs--top Yukawa coupling, and a quadratic CP-odd coupling can be identified:
\begin{equation}
 \begin{aligned}
 \mathcal L &\supset
 -\frac{m_t}{v}\,h\,\bar t
 \left(\kappa_t^h+i\widetilde\kappa_t^h\gamma_5\right)t
 -\frac{m_t}{2v^2}\,h^2\,\bar t
 \left(\kappa_t^{hh}+i\widetilde\kappa_t^{hh}\gamma_5\right)t,
 \end{aligned}
\end{equation}
with
\begin{equation}
\kappa_t^h \simeq1,\qquad
 \widetilde\kappa_t^h\simeq\eta\frac{v^2}{f^2},\qquad
 \widetilde\kappa_t^{hh}\simeq3\eta\frac{v^2}{f^2}.
\end{equation}
These Higgs-top vertices can then induce an effective $W$-$H$ interaction term, with both CP-violating couplings $\widetilde\kappa_t^h$, $\widetilde\kappa_t^{hh}$ contributing at the same parametric order (left panel of Fig.~\ref{fig:cold:top-cp-diagrams})
\begin{equation}
 \Delta\mathcal L
 \sim\frac{N_cg^2}{128\pi^2}\frac{\eta}{2f^2}
 h^2 W^a_{\mu\nu}\widetilde W^{a\mu\nu}.
 \label{eq:cold:top-coeff}
\end{equation}
Matching the estimate~\eqref{eq:cold:top-coeff} onto Eq.~\eqref{eq:cold:operator} gives $\Lambda_{HW}\sim2f/\sqrt{N_c|\eta|}$. 

Note that this is an estimate computed with a top-bottom loop at zero momentum transfer. The characteristic momentum of the Higgs-field configurations is expected to depend on the dilaton and Higgs masses, and can be increased by large bubble-wall boosts. Hence the validity of zero-momentum approximation is not guaranteed. On the other hand, our estimates show that the mixed loops of the elementary quarks and heavy top-partners can provide a comparable contribution to the effective $|H|^2W \tilde W$ interaction, and at the same time do not pose the same concerns regarding the validity of low-momentum expansion. A detailed study of this question is however beyond the scope of the current paper.

The linear CP-violating Higgs coupling $\widetilde\kappa_t^h$ also contributes to the electron EDM via the top--Higgs Barr--Zee diagram (right panel of Fig.~\ref{fig:cold:top-cp-diagrams}). Assuming an SM-like electron Yukawa coupling, the result is $|d_e^{t,h}|\simeq9.0\times10^{-27}|\widetilde\kappa_t^h|\,e\,\mathrm{cm}$~\cite{Brod:2013cp}, which becomes
\begin{equation}
 |d_e^{t,h}|\simeq{5.45\times10^{-28}}
 \left(\frac{1~\mathrm{TeV}}{f/\sqrt{|\eta|}}\right)^2
 e\,\mathrm{cm}.
 \label{eq:cold:edm}
\end{equation}
The limit $|d_e|<4.1\times10^{-30}~e\,\mathrm{cm}$ at 90\% confidence~\cite{Roussy:2023edm} then implies
\begin{equation}
{f}/{\sqrt{|\eta|}}\gtrsim
 {11.5~\mathrm{TeV}}.
\end{equation}
At the reference value of $f=850$~GeV this leads to the bound $|\eta|\lesssim5 \times10^{-3}$. 

An analogous Barr--Zee diagram with dilaton exchange becomes relevant when the two top mass contributions in Eq.~\eqref{eq:cold:mass} have different anomalous dimensions $d \log\lambda_R^{(1,2)}/d \log \mu = \gamma_{t1,2}$. Even after making the top mass real, its phase then varies with the dilaton, giving a pseudoscalar coupling. Using $d M_t/d \chi$ to derive the dilaton couplings we find 
\begin{equation}
 \mathcal L \supset
 -\frac{m_t}{v}\,\hat\chi\,\bar t
 \left(\kappa_t^\chi+i\widetilde\kappa_t^\chi\gamma_5\right)t,
 \qquad
 \widetilde\kappa_t^\chi
 \simeq \eta\,\Delta\gamma_t\,\frac{v}{\chi_0},
 \qquad
 \Delta\gamma_t=\gamma_{t2}-\gamma_{t1}.
\end{equation}
Neglecting Higgs--dilaton mixing, the electron-dilaton coupling is $\kappa_e^\chi\simeq(1+\gamma_e)v/\chi_0$. The corresponding dilaton-mediated electron EDM is~\cite{Brod:2013cp}
\begin{equation*}
 {|d_e^{t,\chi}|}\simeq3.26\times10^{-27}~e~\mathrm{cm}\,
 |\eta\Delta\gamma_t(1+\gamma_e)|\frac{v^2}{\chi_0^2}
 F_{\rm BZ}\!\left(\frac{m_t^2}{m_\chi^2}\right),
\end{equation*}
where $F_{\rm BZ}(x)\simeq\log x+2$ for $x\gg1$. The enhancement towards low dilaton masses is therefore only logarithmic. Over $10\leq m_\chi\leq100$~GeV the loop function varies from about $8$ to $3$. Taking its largest value, the individual dilaton contribution satisfies the EDM limit throughout this window for
\begin{equation}
 {f}/{\sqrt{|\eta|}}\gtrsim19~\mathrm{TeV}
 \sqrt{\frac{|\Delta\gamma_t(1+\gamma_e)|}{N}},
 \qquad \chi_0=\sqrt N f.
 \label{eq:cold:edm-dilaton-bound}
\end{equation}
For $\Delta\gamma_t=\gamma_e=1$ this becomes $f/\sqrt{|\eta|}\gtrsim27/\sqrt N$~TeV. For $\chi_0=\sqrt{6N}f$ the lower limit on $f/\sqrt{|\eta|}$ is weaker by $\sqrt6$.  

The top partners can also contribute to the Higgs-mediated Barr--Zee diagram~\cite{Panico:2017partners}, potentially giving a constraint comparable to or stronger than that from the SM top; its precise size and sign depend on the partner spectrum and mixings.

Combining the Higgs and dilaton contributions conservatively, without relying on cancellations, gives
\begin{equation}
f/\sqrt{|\eta|}\gtrsim11.5\sqrt{1+5.5/N}~\text{TeV}
\end{equation}
for the above benchmark anomalous dimensions and $\chi_0=\sqrt Nf$. Even at $N=3$, where the constraint is strongest, this corresponds to 
\begin{equation}
\Lambda_{HW}\gtrsim22~ \mbox{ TeV}. 
\end{equation}
Note that this bound on $\Lambda_{HW}$ arises from the EDM contribution of the underlying dynamics that generate the $|H|^2 W\widetilde W$ operator, rather than from the operator itself, which yields a weaker bound $\Lambda_{HW}\gtrsim6~ \mbox{ TeV}.$~\cite{Bhusal:2025collisions}.
Comparing with Eq.~\eqref{eq:cold:yieldtarget}, we find that sufficient CP violation for baryogenesis can still be accommodated within the EDM bound.

It is worth noting how little CP violation in the top Yukawa is needed in this scenario. Translating the cold EWBG target in Eq.~\eqref{eq:cold:yieldtarget} into the CP-odd Higgs--top coupling gives $|\widetilde\kappa_t^h|\sim4v^2/(N_c\Lambda_{HW}^2)\sim10^{-5}$. By comparison, conventional EWBG driven by top transport typically requires a variation of the CP-violating phase of the top Yukawa of order $0.1$ across the bubble wall~\cite{deVries:2017ewbg}.
The variation of the phase during the transition should, of course, be distinguished from the CP-odd Higgs--top coupling in the present vacuum, which can even vanish. For instance, in the glueball-like dilaton scenario studied in Ref.~\cite{Bruggisser:2018transition}, typical values of $|\widetilde\kappa_t^h|$ were of order $10^{-4}$--$10^{-3}$, see Fig.~14 therein. In that case, the CP-violating source for baryogenesis arose from the dilaton dependence of the top Yukawa, with the physical Higgs acquiring a CP-odd coupling only through suppressed Higgs--dilaton mixing. Furthermore, the running of the elementary--composite mixings allowed CP violation in the dilaton--top interaction to be enhanced during the transition while remaining small today~\cite{Bruggisser:2018baryon,Bruggisser:2018transition,Bruggisser:2022status}.

A remarkable feature of the cold EWBG mechanism considered here is that even the underlying CP-violating interaction can be very small, without requiring any enhancement during the phase transition. This helps explain why the electron EDM bound, $|\widetilde\kappa_t^h|\lesssim5\times10^{-4}$, leaves ample room for baryogenesis, but also makes the CP-odd interaction difficult to probe directly in $t\bar t h$ production. Even projections using machine-learning techniques at the HL-LHC only reach $|\widetilde\kappa_t^h|\sim0.1$~\cite{Hammad:2025topCP}.

We close this section by noting another possibility suggested by the same CP-violating phase. The CP-odd dilaton--top interaction can induce an operator of the form $\hat\chi W\widetilde W$, allowing the evolving dilaton itself to bias Chern--Simons transitions as bubbles expand and collide.
A similar mechanism has been studied in Ref.~\cite{Mou:2018coldCP}. In our setup, the Higgs norm and the dilaton can evolve on different time scales, so the two sources can provide their strongest bias at different stages of the transition. A real-time simulation could test how well the dilaton bias overlaps with the period of efficient baryon-number violation. The required in this case CP-odd dilaton-top interactions can be introduced even without imposing a constraint on the number of different invariants appearing in the top quark Yukawa matrix.
Two contributions with the same Higgs dependence, a relative phase, and different dilaton dependence, such as those used in Ref.~\cite{Bruggisser:2018baryon}, can be sufficient for this purpose.

\subsection{Nucleation, reheating and gravitational waves}
\label{sec:cold:transition}
\label{sec:cold:reheating}

We will now examine whether the nucleation and reheating temperatures $T_n$ and $T_{\rm reh}$ required by the two scenarios described above can be realised in a dilaton transition. For the QCD axion option, the value of $T_n$ has to reach QCD confinement scale, while the reheating temperature cannot exceed $130$~GeV. For the Higgs-$W$ source, only the second bound on the reheating temperature is relevant.  

Our aim is to assess the phenomenological viability and appeal of a light dilaton, rather than to predict its cosmological transition in a particular stabilisation model. Nevertheless, the substantial supercooling found in Goldberger--Wise constructions provides a plausible setting for the mechanisms discussed above (although sizeable deviations from this picture can arise, for example, in Refs.~\cite{Chacko:2013dra,Agashe:2019lhy,Mishra:2023lrd,Agashe:2020lfz,Mishra:2024cool}). Depending on the potential parameters, nucleation becomes strongly suppressed already for $N_{\rm grav}$ of order a few to ten, allowing the Universe to cool towards QCD temperatures or leaving it trapped in the deconfined phase~\cite{Randall:2006py,vonHarling:2017yew}.  Once QCD confines, however, its condensates modify the dilaton potential and can substantially enhance tunnelling, as demonstrated in Ref.~\cite{vonHarling:2017yew}, increasing the region where the supercooled transition can complete. 

Such low nucleation temperatures are therefore a motivated possibility: they provide the setting required by the QCD-axion source and reduce plasma friction for the Higgs--gauge source, potentially allowing highly relativistic bubble walls. Establishing either mechanism quantitatively would require a joint analysis of nucleation, percolation, wall friction and the subsequent field evolution, which lies beyond our phenomenological scope.  Overall, we regard a sufficiently supercooled, completed transition as a plausible cosmological setting and turn to the reheating temperature. Unlike the nucleation history, its estimate is directly tied to the released vacuum energy and hence more closely connected to the dilaton parameters probed in this work. 

\begin{figure}
 \centering
 \includegraphics[width=\textwidth]{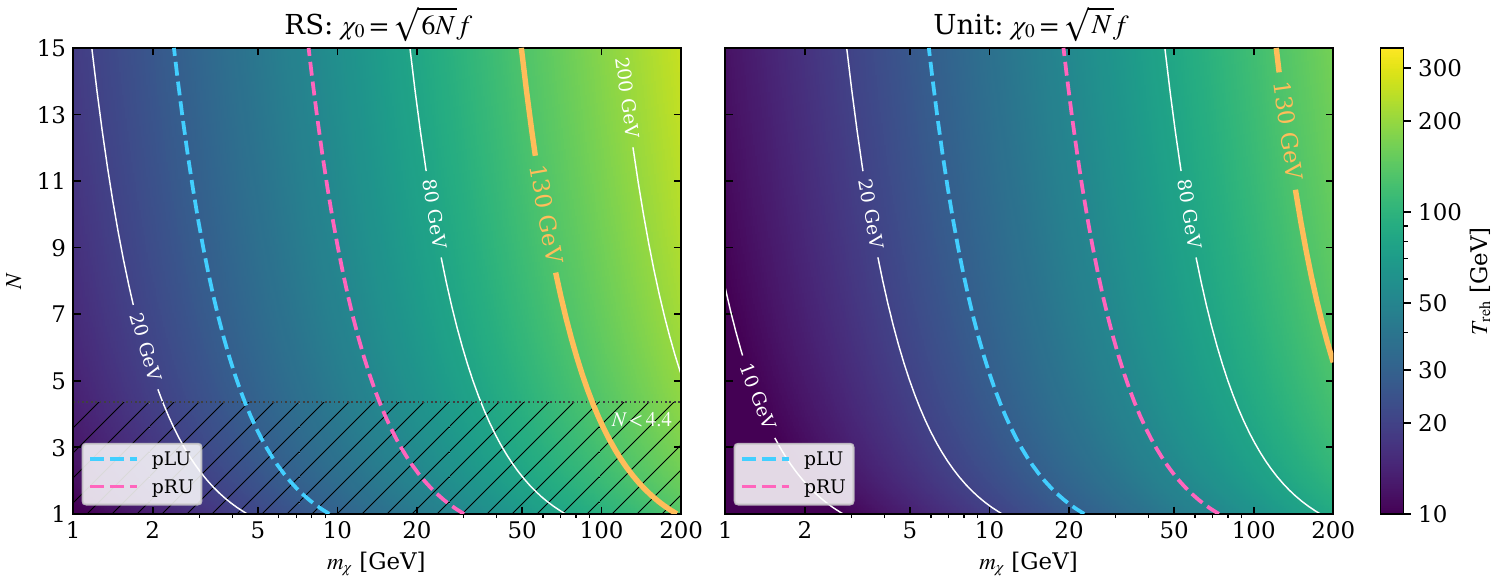}
 \caption{Instantaneous reheating temperature for the two glueball dilaton normalisations (Eq.~\ref{eq:benchmarks}), with $f=850$~GeV, $c_V=1/16$ and $g_{*,\rm reh}=106.75$. The thick orange contour marks the $130$~GeV sphaleron-washout reference; reheating temperatures to its right are too high for preservation of the baryon asymmetry produced via the {\it cold} EWBG mechanism. White contours indicate other reheating temperatures. Blue and pink dashed curves show the strongest reference pLU and pRU flavour bounds from Section~\ref{sec:flavour}: $B_s\to\mu^+\mu^-$ and $B_d$ mixing; masses to the left of each curve are excluded in that texture. 
 Hatching in the Randall--Sundrum (RS) left panel marks $N<4.4$.}
 \label{fig:cold:reheating}
\end{figure}

If the transition does complete, equating energy densities after and before the transition gives
\begin{equation}
 \frac{\pi^2}{30}g_{*,\rm reh}T_{\rm reh}^4
 \simeq E_0+\rho_{\rm rad}(T_n),\qquad
 E_0\simeq c_Vm_\chi^2\chi_0^2,\quad c_V\simeq\frac1{16}.
 \label{eq:cold:reheat}
\end{equation}
The radiation term is negligible for strong supercooling. The vacuum-depth $E_0$ estimate follows from a nearly conformal potential $U=\chi^4F(\log\chi)$ with slowly varying running: the same explicit breaking fixes the depth and the dilaton mass. The coefficient $c_V\simeq1/16$ applies in the slow-running limit of the GW potential~\cite{Randall:2006py} and of the composite dilaton in Ref.~\cite{Bruggisser:2022status}. 

The result depends appreciably on the dilaton normalisation. With $g_{*,\rm reh}=106.75$, the two estimates are
\begin{equation}
 T_{\rm reh}\simeq
 \left(\frac{m_\chi}{100~\mathrm{GeV}}\right)^{1/2}
 \left(\frac{N}{10}\right)^{1/4}
 \left(\frac{f}{850~\mathrm{GeV}}\right)^{1/2}
 \times \begin{cases}167~\mathrm{GeV},&\chi_0=\sqrt{6N}f,\\
 107~\mathrm{GeV},&\chi_0=\sqrt N f.
 \end{cases}
 \label{eq:cold:rhscale}
\end{equation}

Figure~\ref{fig:cold:reheating} displays the reheating temperature for both choices, highlighting the $130$~GeV sphaleron-washout boundary, and flavour physics bounds that we derived previously in Section~\ref{sec:flavour}. The figure illustrates a mass window, bounded from below by flavour observables and from above by reheating at masses of order 100--300~GeV, depending on the dilaton VEV normalisation.  This is an important consistency check, however it does not provide a complete test of the viability of baryogenesis in this scenario. In particular, the implications of baryon inhomogeneities for BBN remain to be assessed~\cite{Fuller:1994inhomogeneous, Bagherian:2025inhomogeneity, Azatov:2026deuterium, Girmohanta:2026transport, Tanaka:2026bbn}.

\begin{figure}
 \centering
 \includegraphics[width=1.\textwidth]{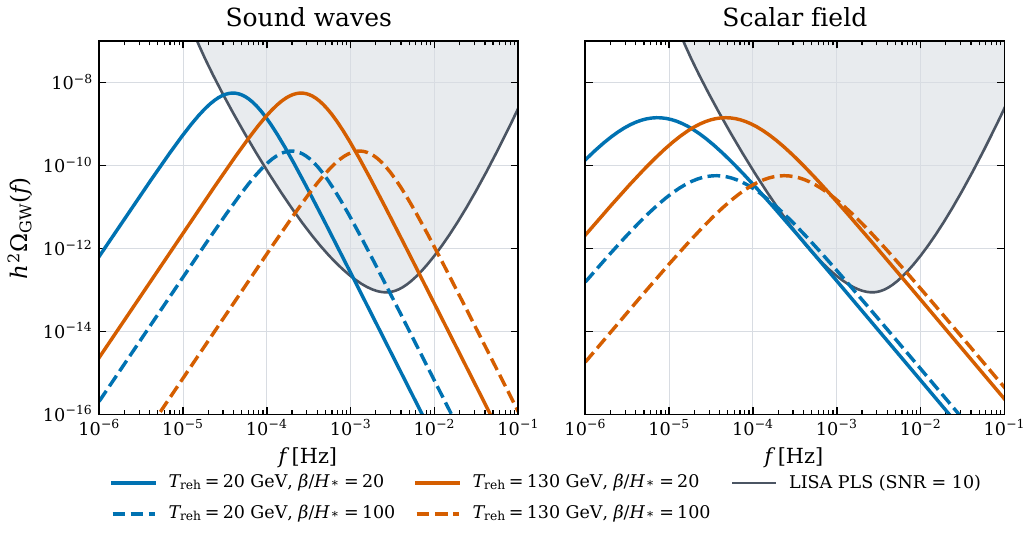}
 \caption{Gravitational-wave spectra sourced by sound waves in the plasma (left) and scalar-field gradients associated with bubble-wall collisions (right). The spectra are computed using the PTPlot prescription~\cite{Weir:PTPlot} with a wall velocity $v_w=0.9$, and the broken power-law template of Ref.~\cite{Caprini:2024hue} in the runaway limit ($v_w=1$), respectively. We consider a phase-transition strength $\alpha=5$, inverse durations $\beta/H_*=\{20,100\}$, and reheating temperatures $T_{\text{reh}}=\{20,130\}$~GeV. Also shown is the projected LISA sensitivity~\cite{LISACosmologyWorkingGroup:2022jok} for three years of observation and a signal-to-noise ratio of 10. The benchmarks are illustrative; a quantitative prediction would require a dedicated study of the phase-transition dynamics.
}
 \label{fig:cold:GW}
\end{figure}

Irrespective of whether the baryon asymmetry is generated during the confinement phase transition, the transition itself can leave an imprint in the form of a stochastic gravitational-wave background. That nearly-conformal potentials naturally lead to a supercooled phase transition with a large signal in gravitational waves was in fact first pointed out in the context of the Randall--Sundrum phase transition \cite{Randall:2006py}.
In Fig.~\ref{fig:cold:GW}, we show representative spectra for a strong first-order phase transition alongside the projected sensitivity of the LISA mission~\cite{LISACosmologyWorkingGroup:2022jok}, illustrating its potential to probe the cosmological dynamics associated with a light dilaton. Motivated by the discussion above, we consider reheating temperatures of $20$ and $130$~GeV, while adopting representative values for the remaining phase-transition parameters, as specified in the figure caption. Although these benchmarks are motivated by the expectation of a strong first-order phase transition, a quantitative prediction of the gravitational-wave spectrum would require a dedicated study of the transition dynamics, which is beyond the scope of this work. In particular, the expected spectrum depends sensitively on the friction exerted by the plasma on the bubble walls, which largely determines whether gravitational waves are predominantly sourced by sound waves in the plasma or by scalar-field gradients in the collisions of runaway bubble walls. It should also be noted that astrophysical foregrounds~\cite{Perego:2025bif} somewhat reduce the LISA sensitivity relative to the curve shown, without altering our qualitative conclusions.

\section{Conclusions}
\label{sec:conclusions}

\begin{figure}
 \centering
 \includegraphics[width=\textwidth]{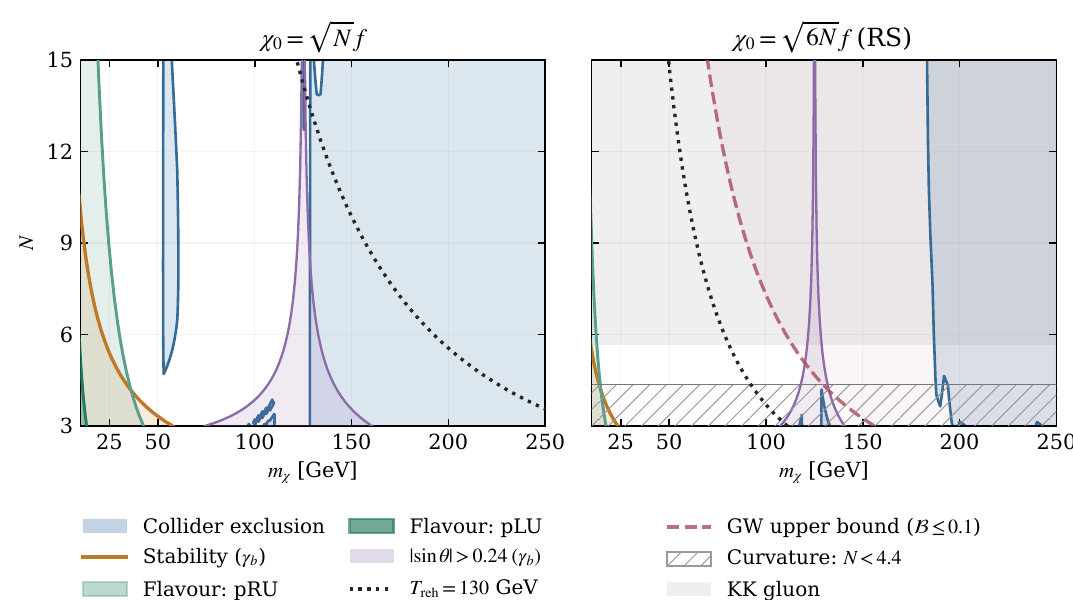}
 \caption{Summary in the $m_\chi$--$N$ plane for $f=850$~GeV and the two dilaton normalisations (Eq.~\ref{eq:benchmarks}). Blue denotes current direct-search exclusions at 95\% CL for $c_{gg}=c_{\gamma\gamma}=1$ (defined in Eq.~\ref{eq:eft:explicit-gauge-counting}) and $\gamma_\psi=0$, where $\gamma_{\psi}$ describes the running of the Yukawa couplings  that induces an additional dilaton coupling, see  Eq.~\eqref{eq:eft:explicit-gauge-counting}, apart from the bottom quark where we assume equal left and right running with $\Lambda_{\rm UV}=10^{18}$~GeV, and including the resulting bottom-induced Higgs--dilaton mixing estimated in Section~\ref{sec:rs:mixing} (in comparison, the Higgs-dilaton mixing was neglected in Fig.~\ref{fig:collider:bounds}). The sign of the off-diagonal mass term is chosen to maximise the collider-allowed area in each panel. The excluded blue island in the left panel around $m_\chi = 60$~GeV is produced by the $\tau \tau$ search~\cite{CMS:2022tautau} due to the non-zero mixing angle. Purple denotes violation of the additional illustrative constraint $|\sin\theta|<0.24$, including the region forbidden by level repulsion. Orange excludes masses below the bottom-quark radiative-stability estimate with $|\delta m_{\chi,b}^2|/m_\chi^2\leq3$. Gauge contributions are not included. Green curves show the lower mass estimates for the pRU and pLU reference flavour patterns of Section~\ref{sec:flavour}, with $|\Delta\gamma|=1$. In the Randall--Sundrum (RS) right panel alone, the red region lies above the Goldberger-Wise upper mass estimate for $\mathcal B\leq0.1$ (Figure~\ref{fig:gw}), and the hatched region violates the nominal curvature criterion $N\gtrsim4.4$. Light grey indicates the illustrative KK-gluon bound $N\lesssim5.7$ from Section~\ref{sec:collider:heavyvectors}. The corresponding bound is omitted from the left panel due to its ambiguity, since increasing the composite-resonance masses by a factor of two relative to the naive estimate $m_*=g_*f$ weakens it to $N\lesssim15$, leaving the plotted range unconstrained. These boundaries are conditional on the assumptions discussed in the text.}
 \label{fig:summary:bounds}
\end{figure}

\begin{figure}
 \centering
 \includegraphics[width=0.6\textwidth]{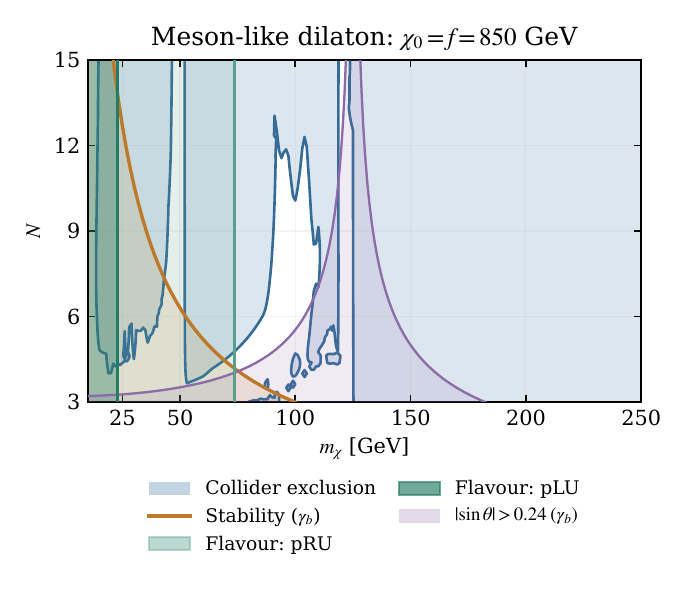}
 \caption{Same as in Fig.~\ref{fig:summary:bounds} but for a meson-like $\chi$, i.e. $\chi_0=f$.}
 \label{fig:summary:bounds:meson}
\end{figure}

The dilaton is the particle associated with spontaneous breaking of approximate conformal symmetry. Its phenomenology becomes particularly predictive when the same strong sector also produces a composite Higgs: the dilaton mass and couplings can then be related to Higgs naturalness and the interactions that generate SM masses. This connection singles out a light-dilaton window between collider, flavour and radiative-stability bounds, illustrated in Figure~\ref{fig:summary:bounds}. The displayed parameters are motivated benchmark choices. Strong-coupling uncertainties and our deliberately limited UV assumptions allow the boundaries to vary, but modest rescalings leave a strong case for the dilaton in the region around 30--130~GeV.

Direct searches define one boundary of the light-dilaton window. Contributions from coloured states in the new strong sector can enhance the dilaton–gluon coupling, strengthening high-mass constraints relative to scalars coupled only through Higgs mixing, while leaving substantial gaps at low masses. The reported hints near 95 GeV add interest to this region.

Flavour and EDM bounds must be assessed within a composite Higgs theory that already protects flavour and CP. We have studied viable symmetry patterns in which the dilaton can also help explain the SM flavour structure. Depending on the pattern, masses in the 10–100 GeV range remain allowed, making future measurements of meson mixing and rare decays complementary probes of a light dilaton.

Radiative stability provides a complementary lower mass estimate, reinforcing the lower edge of the window. Goldberger–Wise stabilisation in Randall--Sundrum models can also yield an upper bound, conditional on the relation between the gauge and gravitational sectors and the validity of the five-dimensional description. Together, these theoretical considerations strengthen the case for probing the light-dilaton window.

Cold electroweak baryogenesis offers a further connection. We showed how CP-violating elementary--composite top-quark mixings can generate both a CP-odd component of the Higgs--top Yukawa coupling and a quadratic CP-odd Higgs coupling to the top quark. These interactions can in turn induce the effective CP-violating operator $|H|^2W\widetilde W$, providing sufficient CP violation to account for the observed baryon asymmetry while satisfying the electron EDM bound. The effective operator $\chi W\widetilde W$ offers an alternative source of CP violation that would be interesting to explore in future work. 
Producing the observed asymmetry also requires a suitable transition and reheating history that could be naturally supplied by the light dilaton. Gravitational waves test the supercooled transition independently of baryogenesis, and can reveal the cosmological role of a scalar accessible to collider searches.

We have also examined the possibility of a meson-like $\chi$ state~\cite{Bruggisser:2022dilaton}, with \(\chi_0=f\). The resulting constraints are shown in Fig.~\ref{fig:summary:bounds:meson}, formally setting \(\chi_0=f\) in the previously derived bounds.
While the resulting enhancement of the dilaton couplings strengthens both collider and flavour constraints, as well as the restrictions from radiative stability and Higgs--dilaton mixing, a viable mass window of about \(40\)--\(120\)~GeV persists. Although this scenario does not admit a straightforward interpretation in terms of minimal holographic constructions, we include it for completeness, motivated by its phenomenological interest, without attempting to establish the conditions for its dynamical realisation in a strongly coupled theory.

A significant part of the light-dilaton window is within reach of forthcoming experiments and the improving sensitivity of existing ones. Our 200~GeV electron--positron collider study illustrates the discovery potential of associated $Z\chi$ production, while dedicated LHC analyses can extend coverage at low masses. Flavour measurements offer another near-term route: LHCb Upgrade II projections give a $B_s\to\mu^+\mu^-$ branching-fraction precision of about 4--5\%, compared with about 9\% currently~\cite{LHCb:2026mumu,LHCb:2026mumuProspects}.  Searches for a light dilaton can build a bridge to the growing gravitational-wave programme, while its discovery could bring collider physics, electroweak naturalness and cosmology into a common experimental picture.

\acknowledgments
We thank Benedict von Harling for collaboration during the early stages of this project and Lukas Allwicher for useful discussions.
This work is supported
by the Deutsche Forschungsgemeinschaft under Germany’s
Excellence Strategy—EXC 2121 “Quantum Universe”—
390833306
and by the Collaborative Research Center SFB1258, the Munich Institute for Astro-, Particle and BioPhysics (MIAPbP), the Excellence Cluster ORIGINS, which is funded by the Deutsche Forschungsgemeinschaft (DFG, German Research Foundation) under Germany's Excellence Strategy -- EXC-2094-390783311.

\appendix
\section{Flavour tensors, rotations and operator bounds}
\label{app:flavour}

\subsection{Mixing matrices and benchmark choices}

The flavour dependence used in Section~\ref{sec:flavour} follows from the mixing matrices of the two partially universal patterns. We take elementary generations as row indices and composite flavours as column indices, and define
\begin{equation}
 T_u=\begin{pmatrix}y_u&0&0\\0&y_c&0\\a y_c&b y_c&y_t\end{pmatrix},\qquad
 T_d=\begin{pmatrix}y_d&0&0\\0&y_s&0\\a' y_s&b' y_s&y_b\end{pmatrix},\qquad
 D_x=\mathrm{diag}(\varepsilon_x,\varepsilon_x,\varepsilon_{x3}).
\end{equation}
In pRU the right-handed mixings carry the universal doublet and singlet strengths, while the left-handed mixings contain the remaining hierarchy. In pLU these roles are reversed. The mixing parametrizations in Sections~4.3.1 and 5.2.1 of Ref.~\cite{Glioti:2024flavour} can be written as
\begin{equation}
\begin{aligned}
 \mathrm{pRU}:&\quad \lambda_u\sim g_*D_u,\qquad\lambda_d\sim g_*D_d,\\
 &\quad\lambda_{q_u}\sim T_uD_u^{-1},\qquad
 \lambda_{q_d}\sim\widetilde U_dT_dD_d^{-1},\\
 \mathrm{pLU}:&\quad \lambda_q\sim g_*D_q,\qquad
 \lambda_u\sim T_u^*D_q^{-1},\qquad
 \lambda_d\sim T_d^*D_q^{-1}R.
\end{aligned}
 \label{eq:app:flavour:mixings}
\end{equation}
Here $R=\mathrm{diag}(O_d,1)$, where $O_d$ is a real $O(2)$ rotation, and the star denotes entrywise conjugation. pRU has separate up- and down-type composite doublet sectors, giving $Y_q\sim\lambda_{q_q}\lambda_q^\dagger/g_*$. pLU has one common left mixing, giving $Y_{u,d}\sim\lambda_q\lambda_{u,d}^\dagger/g_*$.
The diagonal entries of $T_{u,d}$ then agree with the physical Yukawas at leading order. 

For the reference texture estimates we take
\begin{equation}
 |a|=|b|=|b'|=1,\qquad
 |a'|=\begin{cases}1,&\mathrm{pRU},\\0.23\simeq\lambda_C,&\mathrm{pLU},\end{cases}
\end{equation}
These values specify magnitudes; the phases remain generic.

The favourable mixing ranges used for the estimates  in pRU are $\varepsilon_{u3}\sim1$, $\varepsilon_u\sim0.1$--$0.3$, $0.004\lesssim\varepsilon_d\lesssim\varepsilon_{d3}$ and $\varepsilon_{d3}\sim0.03$--$0.2$. For pLU, the summary gives $0.05\sqrt{c_s}\lesssim\varepsilon_q^{\rm opt}\lesssim0.1$, with $\varepsilon_{q3}^{\rm opt}=y_t/g_*$ for $g_*\lesssim3$ and $\varepsilon_{q3}^{\rm opt}\sim0.4/g_*^{1/3}$ for $g_*\gtrsim3$; these choices follow the summaries in Sections~4.3.3 and 5.2.3 of Ref.~\cite{Glioti:2024flavour}. The parameter $c_s$ is the strange-quark hadronic coefficient entering the neutron-EDM estimate ($c_s\sim1$ or $0.01$).

\subsection{Explicit mass rotations}
\label{app:flavour:tensors}

To obtain the physical dilaton vertices, we rotate its couplings with the same matrices that diagonalize fermion masses. We use $Y_q=U_q\widehat y_qV_q^\dagger$, where $U_q$ and $V_q$ rotate the left- and right-handed quarks, respectively. The leading rotations collected in Appendix~B.1 of Ref.~\cite{Glioti:2024flavour} can be expressed through two matrices, with $\mathbf y=(y_1,y_2,y_3)$ and $y_1\ll y_2\ll y_3$:
\begin{align}
 E(a,b;\mathbf y)&=\begin{pmatrix}
 1&-a^*b\,y_1y_2/y_3^2&a^*y_1y_2/y_3^2\\
 ab^*y_1y_2/y_3^2&1&b^*y_2^2/y_3^2\\
 -ay_1y_2/y_3^2&-by_2^2/y_3^2&1
 \end{pmatrix},\nonumber\\
 W(a,b;\mathbf y)&=\begin{pmatrix}
 1&-a^*b\,y_2^2/y_3^2&a^*y_2/y_3\\
 ab^*y_1^2/y_3^2&1&b^*y_2/y_3\\
 -ay_2/y_3&-by_2/y_3&1
 \end{pmatrix}.
 \label{eq:app:flavour:rotations}
\end{align}
For $\mathbf y_u=(y_u,y_c,y_t)$ and $\mathbf y_d=(y_d,y_s,y_b)$, define $E_u=E(a,b;\mathbf y_u)$, $E_d=E(a',b';\mathbf y_d)$ and analogously $W_u,W_d$. The rotations are
\begin{center}
\begin{tabular}{lcccc}\hline
 & $U_u$ & $V_u$ & $U_d$ & $V_d$\\\hline
pRU & $E_u$ & $W_u$ & $\widetilde U_dE_d$ & $W_d$\\
pLU & $W_u^*$ & $E_u^*$ & $R^TW_d^*$ & $E_d^*$\\\hline
\end{tabular}
\end{center}
In both cases $V_{\rm CKM}=U_u^\dagger U_d$.

\subsection{$\Delta F=2$ operators}
\label{app:flavour:matching}

The two flavour-changing vertices generate a restricted set of the standard meson-mixing operators. To compare their coefficients with the published limits, we use the standard colour and chirality conventions of the UTfit Collaboration~\cite{UTfit:2008DeltaF2}, also adopted by Glioti et al.~\cite{Glioti:2024flavour}, with $ij=cu,sd,bd,bs$ for $D,K,B_d,B_s$ mixing, respectively:
\begin{align}
 O_2^{ij}&=(\bar q_{jR}^\alpha q_{iL}^\alpha)(\bar q_{jR}^\beta q_{iL}^\beta),\nonumber\\
 O_4^{ij}&=(\bar q_{jR}^\alpha q_{iL}^\alpha)(\bar q_{jL}^\beta q_{iR}^\beta).
 \label{eq:app:flavour:basis}
\end{align}
$O'_2$ exchanges $L\leftrightarrow R$ in $O_2$; $O_4$ needs no independent prime. Each quark bilinear is a colour singlet. Our convention is
$\Delta\mathcal L=C_2O_2+C'_2O'_2+C_4O_4+\mathrm{h.c.}$, with dimension-minus-two coefficients. 

The scalar coefficients can be compared with the single-operator limits quoted at $\mu=3$~TeV in Ref.~\cite{Glioti:2024flavour}, based on the UTfit 2021 analysis~\cite{UTfit:2021NP}. A later UTfit result is available in the Summer 2025 update~\cite{UTfit:2025NP}. Ref.~\cite{Glioti:2024flavour} states that renormalization changes most coefficient limits by only a few percent, whereas $C_4$ is more strongly affected. We do not repeat the renormalisation-group evolution here. We therefore quote and use only the updated $C_2^{(\prime)}$ limits, taking rounded values from the 2025 update, and retain older $3$~TeV limits for $C_4$. 

Writing $|C_a|<\Lambda_a^{-2}$, the limits are summarized below; all scales are in TeV. The superscript G denotes Eq.~(C.18) of Glioti et al., and the 2025 column gives the updated inputs used for $C_2$ and $C'_2$.
\begin{center}
\begin{tabular}{lrrrl}\hline
System & $\Lambda_2^{\rm G}=\Lambda_2^{\prime\rm G}$ & $\Lambda_2^{25}=\Lambda_2^{\prime25}$ & $\Lambda_4^{\rm G}$ & Constrained part\\\hline
$D$ & $25000$ & $\simeq23900$ & $37000$ & $|\mathrm{Im}\,C_a|$\\
$K$ & $250000$ & $\simeq222000$ & $360000$ & $|\mathrm{Im}\,C_a|$\\
$B_d$ & $2000$ & $\simeq2040$ & $2400$ & $|C_a|$\\
$B_s$ & $600$ & $\simeq487$ & $840$ & $|C_a|$\\\hline
\end{tabular}
\end{center}
The kaon and charm entries test CP violation, while the bottom entries constrain coefficient magnitudes. Parity invariance of QCD gives the same meson-mixing limits for $C_2$ and $C'_2$~\cite{UTfit:2008DeltaF2}.

The scalar vertices give the following coefficient magnitudes directly. We factor out $F_q=|\Delta\gamma_q|^2/(\chi_0^2m_\chi^2)$, with $q=u$ for $D$ mixing and $q=d$ for the other channels. The entries retain the leading hierarchical factors:
\begin{center}
\renewcommand{\arraystretch}{1.65}
\begin{tabular}{llccc}\hline
Scenario & Channel & $|C_2|/F_q$ & $|C'_2|/F_q$ & $|C_4|/F_q$\\\hline
pRU & $D$ & $\dfrac{|ab|^2m_c^6}{2m_t^4}$ & $\dfrac{|ab|^2m_u^2m_c^4}{2m_t^4}$ & $\dfrac{|ab|^2m_um_c^5}{m_t^4}$\\
 & $K$ & $\dfrac{|a'b'|^2m_s^6}{2m_b^4}$ & $\dfrac{|a'b'|^2m_d^2m_s^4}{2m_b^4}$ & $\dfrac{|a'b'|^2m_dm_s^5}{m_b^4}$\\
 & $B_d$ & $\dfrac{|a'|^2m_s^2}{2}$ & $\dfrac{|a'|^2m_d^2m_s^2}{2m_b^2}$ & $\dfrac{|a'|^2m_dm_s^2}{m_b}$\\
 & $B_s$ & $\dfrac{|b'|^2m_s^2}{2}$ & $\dfrac{|b'|^2m_s^4}{2m_b^2}$ & $\dfrac{|b'|^2m_s^3}{m_b}$\\\hline
pLU & $D$ & $\dfrac{|ab|^2m_u^2m_c^4}{2m_t^4}$ & $\dfrac{|ab|^2m_c^6}{2m_t^4}$ & $\dfrac{|ab|^2m_um_c^5}{m_t^4}$\\
 & $K$ & $\dfrac{|a'b'|^2m_d^2m_s^4}{2m_b^4}$ & $\dfrac{|a'b'|^2m_s^6}{2m_b^4}$ & $\dfrac{|a'b'|^2m_dm_s^5}{m_b^4}$\\
 & $B_d$ & $\dfrac{|a'|^2m_d^2m_s^2}{2m_b^2}$ & $\dfrac{|a'|^2m_s^2}{2}$ & $\dfrac{|a'|^2m_dm_s^2}{m_b}$\\
 & $B_s$ & $\dfrac{|b'|^2m_s^4}{2m_b^2}$ & $\dfrac{|b'|^2m_s^2}{2}$ & $\dfrac{|b'|^2m_s^3}{m_b}$\\\hline
\end{tabular}
\end{center}
We assume order-one complex phases to set the bounds:
\begin{equation}
 \chi_0[\mathrm{TeV}]m_\chi[\mathrm{GeV}] \gtrsim |\Delta\gamma_q|\,\Lambda_a[\mathrm{TeV}]
 \sqrt{|C_a|/F_q[\mathrm{GeV}^2]}
\end{equation}
We use $v=246$~GeV and the $3$~TeV Yukawas in Table~7 of Ref.~\cite{Glioti:2024flavour}
\begin{gather}
 (y_u,y_c,y_t)=(5.9\times10^{-6},0.003,0.81),\\
 (y_d,y_s,y_b)=(1.3\times10^{-5},0.00025,0.013),\quad m_q=y_qv/\sqrt2.
\end{gather}
For the benchmark set of $a,a',b,b'$ coefficients, and unit $\Delta \gamma$, the maximal per-channel lower bounds on $\chi_0[\mathrm{TeV}]m_\chi[\mathrm{GeV}]$ are
\begin{center}
\begin{tabular}{lrrrr}\hline
Scenario & $D$ & $K$ & $B_d$ & $B_s$\\\hline
pRU  & $0.121$ & $2.52$ & $62.7$ & $15.0$\\
pLU  & $0.121$ & $0.581$ & $14.43$ & $15.0$\\\hline
\end{tabular}
\end{center}
The pattern explains the leading bottom-meson bounds in the main text.

\clearpage
\bibliographystyle{JHEP}
\bibliography{references}
\end{document}